\documentclass[
  aps,
  prb,
  reprint,
  superscriptaddress,
  nofootinbib,
  longbibliography
]{revtex4-2}

\usepackage[T1]{fontenc}
\usepackage[utf8]{inputenc}
\usepackage[english]{babel}
\usepackage{lmodern}
\usepackage{amsmath,amssymb,amsthm,bm,mathtools}
\usepackage{hyperref}
\usepackage{graphicx}
\usepackage{booktabs}
\usepackage{array}
\usepackage{xcolor}
\hypersetup{colorlinks=true,linkcolor=blue,citecolor=blue,urlcolor=blue}
\usepackage{amsfonts}
\usepackage{ulem}
\usepackage{hyperref}
\usepackage{comment}

\newcommand{\ii}{\mathrm{i}}

\newcommand{\dd}{\mathrm{d}}

\newcommand{\Ione}{\operatorname{1}}
\newcommand{\bfp}{\mathbf{p}}
\newcommand{\bfr}{\mathbf{r}}
\newcommand{\bfw}{\bm{\omega}}
\newcommand{\bft}{\bm{\vartheta}}

\newcommand{\bfsigma}{\bm{\sigma}}

\begin{document}

\title{Virial Identities for types I-IV Weyl Fermions}

\author{E. A. Teplyakov}
\email{egery23@gmail.com}
\affiliation{School of Mathematics and Statistics, Wuhan University, Wuhan 430072, China}

\author{V. A. Chuchalin}
\affiliation{Moscow Institute of Physics and Technology, Institutskiy per. 9, Dolgoprudny 141701, Russia}

\author{H. Fan}
\affiliation{School of Mathematics and Statistics, Wuhan University, Wuhan 430072, China}

\author{Z. Z. Alisultanov}
\email{zaur0102@gmail.com}
\affiliation{Moscow Institute of Physics and Technology, Institutskiy per. 9, Dolgoprudny 141701, Russia}
\affiliation{L.D. Landau Institute for Theoretical Physics, acad. Semenova av.1-a, Chernogolovka
142432, Russia}

\begin{abstract}

Weyl quasiparticles in condensed matter are classified into types I--IV by an effective tetrad whose overtilted sectors are described by non-Hermitian Hamiltonians. We derive stationary virial (dilation) identities directly from the first-order tetrad action, together with the conserved bilinear current and the biorthogonal pairing it induces. The identity separates an explicit tetrad-gradient term from a defect of the operator domain, which is a real-space boundary term in a finite sample and a regulator-edge term for a momentum cutoff. For constant real tetrads the Hamiltonian is pseudo-Hermitian with respect to the temporal-block metric, which fixes the real and complex spectral sectors of the four types. An exactly solvable slab with chiral-bag walls verifies the identity at the level of wavefunctions: the boundary term equals the eigenvalue, and the current-derived pairing proves essential in the quasi-Hermitian sector, where the level spacing is enhanced by the temporal tetrad component and becomes a direct measure of it. A reflecting wall exists only when the normal component of the tilt velocity is smaller than the Fermi velocity; along the tilt axis of a type-II node only current-transmitting identifications remain, the finite-geometry counterpart of the one-way character of a type-I--type-II analog horizon. We also treat smooth type-I--type-II and type-I--type-III interfaces and Landau levels, for which the identity yields an exact scaling relation, an edge sum rule with the boundary term equal to the force on the wall, and a quadratic dependence of the quantum-oscillation frequency on the chemical potential.

\end{abstract}

\maketitle

\section{Introduction}

The virial theorem (VT) establishes an exact relation between the kinetic and potential energies of a system, following directly from the equations of motion in both classical and quantum mechanics~\cite{WeislingerOlivier1974, MarcMcMillan1985}. It provides a useful diagnostic for approximate wavefunctions~\cite{Slater1933} and a constraint in variational calculations~\cite{Lowdin1959}. Its range of applications includes atomic and molecular structure, equations of state, stellar astrophysics, and general relativity~\cite{Fock1930, SlaterKrutter1935, Chandrasekhar1969}. The theorem appears in various forms--scalar and tensorial, with and without surface terms--depending on the boundary conditions and interactions involved~\cite{WeislingerOlivier1974, MarcMcMillan1985}. For Hamiltonians containing spin-orbit and spin-spin interactions, it has been showed that each homogeneous term contributes according to its degree of homogeneity, and derived perturbation relations connecting energy corrections to expectation values of the Hamiltonian components~\cite{Carr1957}. Interest in the VT has persisted because its simple formulation belies a rich structure that must be adapted carefully to different physical settings, particularly when periodic boundary conditions, external constraints, or non-Coulombic forces are present. In relativistic wave equations and in quantum field theory the same idea is more naturally formulated as the response of the energy to a scale transformation or, equivalently, as a relation involving the trace of the energy-momentum tensor. In general relativity, virial identities have also been formulated for
self-gravitating systems.  Bonazzola derived a VT for spherical and stationary axisymmetric spacetimes and showed that the Newtonian VT is recovered in the weak-field limit, while nonstationary spherical systems acquire an additional gravitational-pressure contribution
\cite{Bonazzola1973}.  Later formulations by Gourgoulhon and Bonazzola developed related relativistic virial identities used in relativistic stellar
models \cite{GourgoulhonBonazzola1994, BonazzolaGourgoulhon1994stellar}.  These works are conceptually
important for understanding how metric degrees of freedom enter virial relations in the framework of Einstein's equations. 

The present work generalizes VT to an effective one-particle Dirac (Weyl) Hamiltonian in a prescribed tetrad background. The literature on the VT for the Dirac equation is quite extensive. Rose and Welton obtained the VT for a single Dirac particle in an external electromagnetic field \cite{RoseWelton1952}.
March showed that, for Dirac's equation, the surface term is essential and cannot in general be discarded \cite{March1953}.
Bahcall generalized the VT to many-electron Dirac systems and wrote it in tensor form \cite{Bahcall1961}.
Earlier applications of the VT to graphene and other Dirac
materials emphasized the consequences of linear dispersion and Coulomb
interactions \cite{StokesEtAl2013}. Sokolik, Zabolotskiy, and Lozovik then
showed that in massless Dirac materials the conventional VT is
modified by a momentum-cutoff contribution \cite{Sokolik2016}. In a related
finite-sample setting, the same authors showed that boundary conditions for
massless Dirac electrons generate additional boundary-integral terms in the
virial and Hellmann--Feynman theorems \cite{Sokolik2020}. %These results are important for the present work because our stationary Weyl identity distinguishes a real-space boundary contribution from a regulator-edge response associated with an ultraviolet momentum cutoff.% 
Next, Gaite analyzed the relativistic VT from the viewpoint of scale invariance and the trace anomaly \cite{Gaite2013}.
These works are directly relevant to the present paper because they clarify the roles of external fields, boundary terms, many-body interactions, ultraviolet cutoffs, and scale anomaly. 
In solid-state settings, Weislinger
and Olivier showed that Bloch-type periodic wave functions give a corrective
surface integral because the wave function and its derivatives do not vanish
at the cell boundary \cite{WeislingerOlivier1974}.  A general discussion of
surface terms, generalized currents, and constrained quantum VTs
is given in Ref.~\cite{MarcMcMillan1985}.  However, none of these works account for the curved-spacetime effects for Weyl fermions that are central to the recent four-type classification.

Nissinen and Volovik introduced the classification of interacting Weyl points into types I, II, III, and IV in terms of the signs of effective metric components \cite{NissinenVolovik2017,AlisultanovIdrisov2023}. The overtilted type-II regime was first identified in band-structure studies of WTe$_2$~\cite{SoluyanovEtAl2015}.
Alisultanov and Idrisov showed~\cite{AlisultanovIdrisov2023} that such a classification
follows from the effective tetrad action
\begin{equation}
S=\int d^4x\,\sqrt{-g}\;i\,\bar\psi\,\gamma^{a}e^{\mu}{}_{a}\,\partial_\mu\psi ,
\label{Dirac action}
\end{equation}
where $g^{\mu\nu}=e^\mu{}_a e^\nu{}_b\eta^{ab}$ is the inverse effective metric and $a,b$ are
local-frame indices. We use Eq.~\eqref{Dirac action} as the parent action for types I--IV,
paying special attention to the non-Hermitian type-III and type-IV sectors~\cite{AlisultanovIdrisov2023}. Here $\dd^4x$ is the coordinate four-volume, $g=\det(g_{\mu\nu})$ and $e^\mu{}_{a}$ is the inverse tetrad, $\eta_{ab}=\operatorname{diag}(1,-1,-1,-1)$,  $\bar\psi=\psi^\dagger\gamma^0$, $\gamma^a$ are flat-frame Dirac matrices, $\partial_\mu=\partial/\partial x^\mu$. Interestingly, in a Weyl semimetals such an action can be obtained by taking into account the overlap between Bloch bands (see~\cite{alisultanov2023tilt}). Generalized virial relations for non-Hermitian systems have already
been formulated in abstract biorthogonal settings
\cite{HajongModakMandal2024}. The new element considered here is the
current-derived pairing and the explicit tetrad-gradient and
operator-domain response of the generalized Weyl eigenvalue pencil
associated with the effective type-I--type-IV model. We also distinguish the real-space boundary defect from the regulator-edge contribution and from the separate contribution due to scale-dependent effective parameters.

The article is organized as follows. Section~\ref{sec:model} introduces the tetrad action, the stationary Weyl pencil, the conserved current and the biorthogonal pairing, and formulates the virial identity with its tetrad-gradient, boundary, and regulator-edge contributions. Section~\ref{sec:isotropic} treats the constant isotropic tetrad, its pseudo-Hermitian spectral structure, and the resulting virial identities for the four types. Section~\ref{sec:applications} contains the applications: a slab with chiral-bag walls and the orientation-dependent existence of reflecting walls (Sec.~\ref{sec:slab}), smooth type-I--type-II and type-I--type-III tilt interfaces (Secs.~\ref{sec:horizon-example} and~\ref{sec:type13-interface}), and Landau levels, including the edge sum rule and quantum oscillations (Sec.~\ref{sec:landau}). Our conclusions are given in Sec.~\ref{conclusion}, and Appendices~\ref{app:conventions-chirality}--\ref{app:cutoff} collect the tetrad conventions, the dilation algebra, and the derivations of the boundary and regulator-edge contributions.

\section{Effective tetrad model and stationary Weyl pencil}
\label{sec:model}

In this section we describe the effective tetrad model, introduce the right and left fields, the conserved current, and the biorthogonal pairing, and pass to the stationary eigenvalue problem. The virial identity is formulated both for the original pencil and for the effective Hamiltonian. 

\subsection{Model Hamiltonian and eigenvalues problem}

Our model is based on the Eq.~\eqref{Dirac action}. It is the unsymmetrized first-order action used for the
type-I--type-IV model of Ref.~\cite{AlisultanovIdrisov2023}.
It does not contain the full spin connection of a generally
covariant Dirac theory~\cite{BirrellDavies1982,ParkerToms2009,HuangParker2009}. We therefore interpret Eq.~\eqref{Dirac action} as
an effective model.

Independent variations with respect to $\bar\psi$ and $\psi$ give
\begin{gather}
\gamma^a e^\mu{}_a\partial_\mu\psi_{\rm R}=0,
\label{eq5}
\\
\partial_\mu\!\left(\sqrt{-g}\,\bar\psi_{\rm L}
\gamma^a e^\mu{}_a\right)=0.
\label{eq:left-field-equation}
\end{gather}
Here $\psi_{\rm R}$ is the right field solving the Euler--Lagrange equation, whereas $\bar\psi_{\rm L}$ is the independent dual left field. The labels ${\rm R,L}$ in these equations denote biorthogonal right and left. For the left-right current we have
\begin{equation}
J^\mu_{\rm LR}
=
\sqrt{-g}\,\bar\psi_{\rm L}\gamma^a e^\mu{}_a\psi_{\rm R},
~~
\partial_\mu J^\mu_{\rm LR}=0.
\label{eq:LR-current}
\end{equation}
The detailed variation is given in
Appendix~\ref{app:conventions-chirality}.

For a fixed chirality $\chi=\pm1$, define
\begin{equation}
\Sigma_\chi^a=(\Ione,\chi\bm\sigma).
\label{eq:Sigma-chirality}
\end{equation}
where $\bm{\sigma}=(\sigma_x,\sigma_y,\sigma_z)$ are the Pauli
matrices, $\Ione$ is the $2\times2$ identity. In the chiral representation the
four-component spinor decomposes as $\psi^{\chi}=(\psi^+,\psi^-)^T$, and the
four-component equation~\eqref{eq5} splits into two decoupled
two-component blocks (Appendix~\ref{app:conventions-chirality}). Both
blocks are described by a single two-component Weyl spinor
$\psi_R^{\chi}$, which from now on replaces the four-component
$\psi_{\rm R}$. The corresponding two-component Weyl equation is
\begin{equation}
\Sigma_\chi^a e^\mu{}_a\partial_\mu\psi_R^{\chi}=0.
\label{eq10}
\end{equation}
We use $x^0=v_*t$, where $v_*$ is the fixed reference velocity, assume $\partial_0e^\mu{}_a=0$, and set
$\psi_R^{\chi}(t,\bfr)=\exp(-\ii Et)\phi_\chi(\bfr)$. The stationary
equation is then the generalized eigenvalue problem
\begin{equation}
Q_\chi\phi_\chi=E M_\chi\phi_\chi,
\label{eq15}
\end{equation}
where
\begin{equation}
M_\chi(\bfr)
=
\frac{1}{v_*}\Sigma_\chi^a e^0{}_a(\bfr),~
Q_\chi(\bfr,\bfp)
=
\Sigma_\chi^a e^i{}_a(\bfr)\hat{p}_i,
\label{eq16}
\end{equation}
where $\hat p_i=-\ii\partial_i$ acts on the spinor to its right. We define $Q_\chi-E M_\chi$ as an eigenvalue pencil. The temporal component of Eq.~\eqref{eq:LR-current} fixes the
conserved stationary pairing,
\begin{equation}
N_{\rm LR}
=
\int_\Sigma\dd^3x\,\sqrt{-g}\,
\eta_\chi^\dagger M_\chi\phi_\chi,
\label{eq:natural-pairing}
\end{equation}
where $\Sigma$ denotes the constant-time slice $x^0=\mathrm{const}$ on
which the stationary problem is posed; $\eta_\chi(\bfr)$ is the
stationary profile of the independent left (row) solution,
$\left(\psi_L^\chi\right)^\dagger(t,\bfr)=e^{+\ii Et}\eta_\chi^\dagger(\bfr)$,
introduced in Appendix~\ref{app:conventions-chirality}. Up to the factor $v_*$, $N_{\rm LR}$ is the conserved charge
$\int_\Sigma\dd^3x\,J^0_{\rm LR}$ of the
current~\eqref{eq:LR-current}, which is why it is time independent
even for complex $E$.
It is convenient to define
\begin{equation}
\Psi_R=\phi_\chi,~
\Psi_L^\dagger
=
\sqrt{-g}\,\eta_\chi^\dagger M_\chi,
\label{eq:densitized-left-state}
\end{equation}
where $\Psi_R$ is the right Hamiltonian ket and $\Psi_L^\dagger$ is the densitized left row. This definition rewrites the conserved weighted pairing as an ordinary-looking coordinate integral
so that
$N_{\rm LR}=\int\dd^3x\,\Psi_L^\dagger\Psi_R$.

Whenever $\det M_\chi\neq0$, the pencil can be reduced to
\begin{equation}
H_{W,\chi}\Psi_R=E\Psi_R,~
H_{W,\chi}
=
M_\chi^{-1}Q_\chi
=
A_\chi^i(\bfr)\hat{p}_i.
\label{eq17}
\end{equation}
It contains both the inverse temporal block $M_\chi^{-1}$ and the spatial tetrad component $e^i{}_{a}$.
The corresponding formal differential adjoint is
\begin{equation}
H_{W,\chi}^{\mathrm f\dagger}
=
\hat{p}_iA_\chi^{i\dagger}
=
A_\chi^{i\dagger}\hat{p}_i
-\ii\,\partial_iA_\chi^{i\dagger}.
\label{eq:formal-adjoint-ordering}
\end{equation}
Here the superscript ${\rm f}\dagger$ denotes the formal differential adjoint before domains and boundary conditions are fixed. 

To simplify the notation below, we suppress the fixed chirality label and write
\begin{equation}
M\equiv M_\chi,~
Q\equiv Q_\chi,~
\Sigma^a\equiv\Sigma_\chi^a,~
A^i\equiv A_\chi^i.
\label{eq:suppressed-chirality-label}
\end{equation}
The fixed chirality label is suppressed only to shorten subsequent formulas. When $\det M_\chi=0$, Eq.~\eqref{eq17} is not defined and the
pencil Eq.~\eqref{eq15} must be retained. Additional interface or
matching conditions require a microscopic completion and do not
follow from the singular pencil alone.

The generalized eigenvalue problem in Eq.~\eqref{eq15} permits a formulation that does not require $M^{-1}$.  Define
\begin{equation}
\langle\eta|O|\phi\rangle_g
=
\int_\Sigma\dd^3x\,\sqrt{-g}\,\eta^\dagger O\phi,~
N_M=\langle\eta|M|\phi\rangle_g ,
\label{eq:weighted-bracket}
\end{equation}
where $O$ is an arbitrary operator acting on the right spinor, and $N_M$ is the corresponding pencil normalization. This is the preferred form at, or near, a point where $\det M=0$ and  the Hamiltonian representation is singular.  If $M$ is invertible, the densitized left covector in Eq.~\eqref{eq:densitized-left-state} converts the natural pencil normalization into the flat-looking Hamiltonian overlap.  

%\subsection{Generator of dilatations and elementary commutators}

\subsection{Virial identity before inversion of the temporal block}
\label{sec:pencil-virial}

For one particle in three spatial dimensions the generator of spatial dilatations is \cite{Kleban1979}
\begin{equation}
G=\frac12(x^i \hat{p}_i+\hat{p}_i x^i) .
\label{eq19}
\end{equation}

The operator $G$ generates infinitesimal scale transformations of coordinates and momenta.
The symmetric ordering is chosen so that $G$ has the standard Hermitian form when boundary terms vanish. It is important to note that $G$ is not assumed to be an exact symmetry generator of the stationary Hamiltonian.  In the VT $G$ is used as the generator of a virtual scale transformation.  Therefore the commutator $[H,G]$ is not required to vanish as an operator.  Rather, this commutator measures the scaling weight of the Hamiltonian and gives the virial relation after taking the stationary-state matrix element.  For example, for a constant-coefficient Weyl Hamiltonian $H_W=A^i \hat{p}_i$ one obtains $[H_W,G]=-\ii H_W$, not zero.  The condition $\langle\Psi_L|[H,G]|\Psi_R\rangle=0$ holds only formally when the states and $G$ belong to a common invariant domain and when no boundary or cutoff contribution is present.
Using the standard commutators $[p_i,G]=-\ii p_i,~
[A^i(\bfr),G]=\ii x^k\partial_kA^i$,
for the commutator of the Weyl Hamiltonian kinetic part whose derivation is summarized in Appendix~\ref{app:commutators}, we obtain

\begin{equation}
[H_W,G]
=
-\ii\Big(H_W-x^k\partial_k H_W\Big) .
\label{eq39}
\end{equation}

The second term $x^k\partial_kH_W\equiv x^k(\partial_kA^i)p_i$ is the geometric scale derivative of the Hamiltonian coefficients which acts only on the position-dependent coefficient matrices.
If the tetrad is spatially constant, then $\partial_kA^i=0$ and the second term vanishes.

For the Hamiltonian formulas below, $|\Psi_R\rangle\in D(H)$ is the right state and $|\Psi_L\rangle\in D(H^\dagger)$ defines the densitized left covector derived in Eq.~\eqref{eq:densitized-left-state} ($D(H)$ and $D(H^\dagger)$ are domains of the $H$ and $H^\dagger$).  We assume that $E_n$ is an isolated eigenvalue and that the operator is diagonalizable in the spectral sector under consideration:
\begin{equation}
H|\Psi_R\rangle=E|\Psi_R\rangle,\qquad
H^\dagger|\Psi_L\rangle=E^*|\Psi_L\rangle.
\label{eq43a}
\end{equation}
Here $E^*$ is the complex conjugate eigenvalue of the left ket, and $\langle\Psi_L|H=E\langle\Psi_L|$ is the corresponding left-row equation.
The normalized biorthogonal expectation value is therefore
\begin{equation}
\langle O\rangle_{LR}
=
\frac{\langle\Psi_L|O|\Psi_R\rangle}{\langle\Psi_L|\Psi_R\rangle}
=
\frac{\displaystyle\int_\Sigma\dd^3x\,\sqrt{-g}\,\eta^\dagger M O\phi}
{\displaystyle\int_\Sigma\dd^3x\,\sqrt{-g}\,\eta^\dagger M\phi},
\label{eq43b}
\end{equation}
where $\langle\Psi_L|\Psi_R\rangle\neq0$. Here $O$ is any operator whose matrix element exists on the chosen domains. The denominator is the conserved current-derived overlap and must be nonzero.
Thus the flat-looking overlap is merely a notation for the current-derived tetrad-weighted pairing.  At an exceptional point the eigenvectors coalesce and the simple normalization in Eq.~\eqref{eq43b} may become singular; such points require a defective-spectrum or Jordan-chain treatment and are excluded here~\cite{Brody2014,Mostafazadeh2010,BergholtzBudichKunst2021,SimEtAl2025}.

If the dilation generator preserved the complete operator domain, the
stationary left--right matrix element would satisfy
\begin{equation}
\langle\Psi_L|[H,G]|\Psi_R\rangle=0.
\label{eq43c}
\end{equation}
In a compact or regularized problem, however, the domain need not be invariant
under $G$. We therefore write
\begin{equation}
\langle\Psi_L|[H,G]|\Psi_R\rangle
=
-\ii\,\langle\Psi_L|\Psi_R\rangle\,\mathcal D_G.
\label{eq43}
\end{equation}
Here $\mathcal D_G$ is defined by this equation as the normalized failure of domain invariance under dilation. It may be real or complex in a biorthogonal problem.
The quantity $\mathcal D_G$ denotes the defect of the operator domain under
the canonical spatial dilation. For a finite sample without a momentum
cutoff,
\begin{equation}
\mathcal D_G=\mathcal S_{\partial\Sigma}
\end{equation}
is the real-space surface contribution associated with the boundary $\partial\Sigma$ of the constant-time region \cite{EsteveFalcetoGiri2012,Sokolik2020}.
For an infinite or periodic cutoff-regularized problem,
\begin{equation}
\mathcal D_G=\mathcal C_\Lambda
\end{equation}
is the regulator-edge contribution produced by a momentum cutoff $\Lambda$ in an infinite or periodic problem \cite{Sokolik2016,Sokolik2020}.
The two contributions can be added only if the chosen regulator preserves the
real-space boundary domain.

Now consider the Hamiltonian
\begin{equation}
H=H_W+U,
\label{eq43d}
\end{equation}
where $H_W$ is the first-order Weyl kinetic operator and $U(\bfr)$ is a real scalar potential times the $2\times2$ identity. A matrix-valued or non-Hermitian perturbation
would require the corresponding modification of the left
stationary equation and of the biorthogonal pairing.
Substituting Eq.~(\ref{eq39}), Eq.~(\ref{eq40}), (\ref{eq43d}), into the left-hand side of Eq.~(\ref{eq43}), we obtain
\begin{gather}
\langle\Psi_L|[H,G]|\Psi_R\rangle
=
\langle\Psi_L|[H_W,G]|\Psi_R\rangle
+\nonumber\\
+\langle\Psi_L|[U,G]|\Psi_R\rangle=
-\ii\langle\Psi_L|H_W|\Psi_R\rangle+\nonumber\\
+\ii\langle\Psi_L|x^k\partial_kH_W|\Psi_R\rangle
+\ii\langle\Psi_L|x^k\partial_kU|\Psi_R\rangle.
\label{eq43e}
\end{gather}
All matrix elements use the same left--right pair.
Now equate Eq.~(\ref{eq43e}) to Eq.~(\ref{eq43}).
One obtains
\begin{gather}
\langle\Psi_L|H_W|\Psi_R\rangle
={}
\langle\Psi_L|x^k\partial_kH_W|\Psi_R\rangle
+\nonumber\\
+\langle\Psi_L|x^k\partial_kU|\Psi_R\rangle
+
\langle\Psi_L|\Psi_R\rangle\,\mathcal D_G .
\label{eq43g}
\end{gather}
Finally, divide by $\langle\Psi_L|\Psi_R\rangle$ if this overlap is nonzero:
\begin{equation}
\langle H_W\rangle_{\rm LR}
=
\left\langle x^k\partial_kH_W\right\rangle_{\rm LR}
+
\left\langle x^k\partial_kU\right\rangle_{\rm LR}
+
\mathcal D_G.
\label{eq44main}
\end{equation}
Equation~\eqref{eq44main} is the central Hamiltonian virial identity; $\mathcal D_G$ must be specialized to the physical domain of the problem.

The real-space realization $\mathcal S_{\partial\Sigma}$ is derived in
Appendix~\ref{app:boundary}. The regulator-edge realization
$\mathcal C_\Lambda$ and the separate parameter response
$\mathcal R_\Lambda$ are derived in Appendix~\ref{app:cutoff}.
We reserve the term ``scale anomaly'' for a finite,
regulator-independent renormalized remainder; no such remainder is assumed in
the present one-particle calculation.
Next, we will give some helpfull calculations for these quantities. The explicit calculation of the boundary term is collected in
Appendix~\ref{app:boundary}.

\subsection{Explicit tetrad form of the geometric term}

Equation~(\ref{eq44main}) contains the term $x^k\partial_kH_W$.
We now write it entirely in tetrad variables.
From Eq.~(\ref{eq17}) and Eq.~(\ref{eq16}),
\begin{equation}
H
=
M^{-1}(\bfr)\,\Sigma^a e^i{}_{a}(\bfr)\,\hat{p}_i +U(\bfr).
\label{eq61}
\end{equation}
Therefore
\begin{gather}
x^k\partial_kH_W 
+x^k\partial_kU=\nonumber\\
x^k\partial_kU+x^k M^{-1}
\Big[
\Sigma^a\partial_k e^i{}_{a}
-
(\partial_kM)M^{-1}\Sigma^b e^i{}_{b}
\Big]p_i.
\label{eq62}
\end{gather}
Here $x^k\partial_k$ is the Euler dilation derivative of the coefficient $M^{-1}\Sigma^a e^i{}_{a}$. The derivative $\partial_k$ acts only on the explicit coordinate dependence of the tetrad coefficients and of $M^{-1}$. We have used the following matrix identity
$\partial_k(M^{-1})=-M^{-1}(\partial_kM)M^{-1}$.
The first bracketed term is the direct spatial-tetrad gradient and the second is the correction induced by the position dependence of the temporal block $M$. The first term inside the square brackets is the direct scale derivative of the spatial tetrad coefficients. Equation~(\ref{eq62}) is the explicit geometric contribution of the curved tetrad background to the VT.

\subsection{Domain contributions}
\label{sec:domain-contributions}

\subsubsection{Real-space boundary contribution}
\label{sec:boundary-main}

In coordinate representation, the generator of spatial dilatations in
three dimensions is
\begin{equation}
G=-\ii\left(x^j\partial_j+\frac{3}{2}\right).
\label{eq:G-coordinate}
\end{equation}
Its short derivation and its elementary boundary form are given in
Appendix~\ref{app:boundary}. Using Eq.~(\ref{eq17}) and the formal adjoint in Eq.~(\ref{eq:formal-adjoint-ordering}), integration by parts gives the Green identity (see Appendix~\ref{app:boundary})
\begin{equation}
\langle\Phi|H_W|\Psi\rangle
-
\langle H_W^{\mathrm{f}\dagger}\Phi|\Psi\rangle
=
-\ii\oint_{\partial\Sigma}\dd S_i\,
\Phi^\dagger A^i\Psi .
\label{eq:green-identity-main}
\end{equation}
Here $\Phi$ and $\Psi$ are arbitrary test spinors local to this identity. The directed surface element is $\dd S_i=n_i\dd S$. The boundary conditions, and hence the domains $D(H_W)$ and
$D(H_W^\dagger)$, are part of the definition of the Weyl problem. Even
when $\Psi_R\in D(H)$, the dilated state $G\Psi_R$ need not belong to the
same domain. The virial surface term measures precisely this failure of
domain invariance
\cite{March1953,Sokolik2020,EsteveFalcetoGiri2012}.

The current-derived left covector introduced above satisfies
\begin{equation}
\Psi_L^\dagger A^i
=
\sqrt{-g}\,\eta^\dagger \Sigma^a e^i{}_{a}.
\label{eq:left-flux-identity}
\end{equation}
The equation identifies the Hamiltonian flux factor $\Psi_L^\dagger A^i$ with the spatial component of the action-derived bilinear current.
Consequently, the matrix factor in the surface integrand is inherited
from the spatial component of the conserved left--right bilinear
current.

For the full stationary Hamiltonian $H=H_W+U(\bfr)$ the left and right stationary equations imply (see Appendix~\ref{app:boundary})
\begin{equation}
\langle\Psi_L|[H,G]|\Psi_R\rangle_{\partial\Sigma}
=
-\ii\oint_{\partial\Sigma}\dd S_i\,
\Psi_L^\dagger A^iG\Psi_R .
\label{eq:comm-boundary-main}
\end{equation}
The scalar potential produces no additional real-space surface term,
because it contains no spatial derivative. With
$N_{LR}=\langle\Psi_L|\Psi_R\rangle$, the boundary contribution entering
the stationary virial identity is therefore
\begin{equation}
\mathcal S_{\partial\Sigma}
=
\frac{1}{N_{LR}}
\oint_{\partial\Sigma}\dd S_i\,
\Psi_L^\dagger A^iG\Psi_R .
\label{eq:S-boundary-main-G}
\end{equation}
Using Eq.~\eqref{eq:G-coordinate}, this becomes
\begin{equation}
\mathcal S_{\partial\Sigma}
=
-\frac{\ii}{N_{LR}}
\oint_{\partial\Sigma}\dd S_i\,
\Psi_L^\dagger A^i
\left(x^j\partial_j+\frac{3}{2}\right)\Psi_R .
\label{eq:S-boundary-main-explicit}
\end{equation}
The integration is over the physical boundary of the spatial region. The complete integration-by-parts derivation, the corresponding boundary
form, and the constant-tetrad specializations are collected in
Appendix~\ref{app:boundary}.

\subsubsection{Regulator-edge contribution and parameter response}
\label{sec:cutoff-main}
We now turn to the calculation of the regulator-edge term $\mathcal C_\Lambda$. Following the momentum-cutoff projector approach of the work \cite{Sokolik2016}, we examine how spatial dilation changes the projector defining the allowed momentum range. We adapt this construction to the the present Weyl model. The resulting regulator contribution is distinguished from the parameter response $\mathcal R_\Lambda$, which accounts for the explicit cutoff dependence of the effective Hamiltonian parameters. The detailed derivation and the conditions underlying this separation are given in Appendix \ref{app:cutoff}.

Let
\begin{equation}
H_\Lambda
=
P_\Lambda h(\Lambda)P_\Lambda,
\end{equation}
Here $P_\Lambda$ is the projector onto the regulated momentum domain, $h(\Lambda)$ is the unprojected effective Hamiltonian, and $H_\Lambda$ is the regulated operator. The same symbol $\Lambda$ sets the ultraviolet momentum scale. 
\begin{equation}
[P_\Lambda,G]
=
\ii\Lambda\partial_\Lambda P_\Lambda,
\label{eq:projector-commutator-corrected}
\end{equation}
$\partial_\Lambda$ differentiates the projector with respect to the cutoff, not with respect to a coordinate. The identity states that dilation moves the cutoff surface.
The ordinary dilation commutator generates only
\begin{equation}
\mathcal C_\Lambda
=
\frac{\Lambda}{N_{\rm LR}}
\left\langle\Psi_L\left|
(\partial_\Lambda P_\Lambda)hP_\Lambda
+
P_\Lambda h(\partial_\Lambda P_\Lambda)
\right|\Psi_R\right\rangle.
\label{eq:cutoff-domain-contribution}
\end{equation}
Here $\mathcal C_\Lambda$ is normalized by $N_{LR}$ and contains only derivatives of the projector. It is the contribution generated by the canonical commutator with $G$.

Explicit cutoff dependence of the effective parameters gives the
distinct response
\begin{equation}
\mathcal R_\Lambda
=
\frac{\Lambda}{N_{\rm LR}}
\left\langle\Psi_L\left|
P_\Lambda(\partial_\Lambda h)P_\Lambda
\right|\Psi_R\right\rangle.
\label{eq:RG-response}
\end{equation}
$\mathcal R_\Lambda$ measures the explicit cutoff dependence of the effective Hamiltonian parameters at fixed projector. Here $\mathcal{R}_{\Lambda}$ is the contribution from the
scale dependence of the effective Hamiltonian parameters,
referred to below as the parameter response. The derivative
$\partial_{\Lambda}$ acts only on $h$ and does not
differentiate the regulator projectors. This contribution
is distinct from the regulator-edge term $C_{\Lambda}$.
It is not generated by the canonical spatial dilation,
which does not differentiate the effective parameters with
respect to $\Lambda$, and is therefore not part of the
domain defect $D_G$. If $\partial_{\Lambda}h=0$, then
$\mathcal{R}_{\Lambda}=0$.

For an isolated differentiable eigenvalue, the biorthogonal
Hellmann--Feynman relation instead gives \cite{EsteveFalcetoGarciaCanal2010,HajongModakMandal2024}
\begin{equation}
\Lambda\frac{\dd E}{\dd\Lambda}
=
\mathcal C_\Lambda+\mathcal R_\Lambda.
\label{eq:HF-cutoff-RG}
\end{equation}
Here the total derivative of an isolated eigenvalue with respect to $\Lambda$ splits into the regulator-edge part $\mathcal C_\Lambda$ and parameter contribution $\mathcal R_\Lambda$. Thus a full $\Lambda$ derivative of the energy should not be
identified with the ordinary virial commutator unless
$\mathcal R_\Lambda=0$ or an extended scale transformation acting
on the couplings is explicitly defined.

\section{Constant isotropic tetrad and spectral structure}
\label{sec:isotropic}
Having established the general virial identity and distinguished the real-space boundary, regulator-edge, and parameter responses, we now turn to the spectral properties of the Weyl model. To obtain explicit results, we specialize to a constant isotropic tetrad with real parameters. The spatial coefficient-gradient contribution vanishes, while the generalized eigenvalue problem can be analyzed explicitly in terms of the temporal and spatial tetrad blocks. This allows us to examine the metric-sign classification, pseudo-Hermiticity, and the real and complex energy branches of the four Weyl types. The corresponding virial identities will then be discussed with the boundary and regulator contributions treated according to the chosen operator domain.

\begin{figure}[t]
\includegraphics[width=\columnwidth]{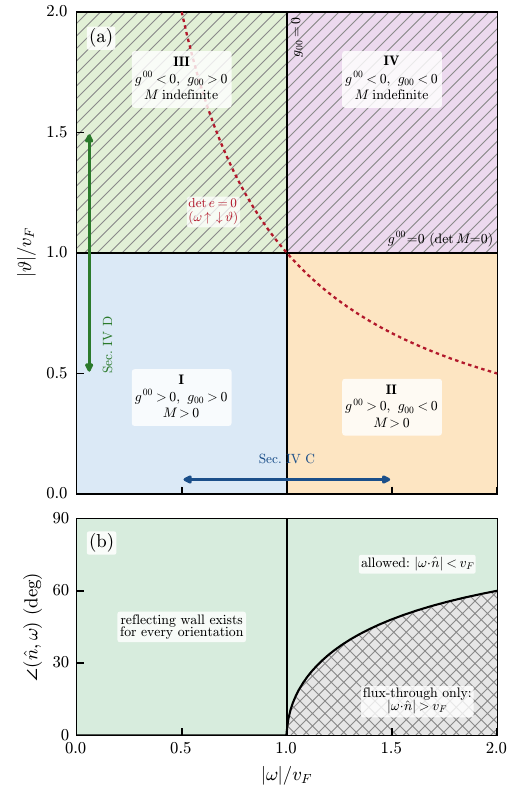}
\caption{(a) Phase diagram of the real isotropic Weyl model in the plane
$(|\boldsymbol\omega|/v_F,\,|\boldsymbol\vartheta|/v_F)$ (Table~I). The solid lines are the null
surfaces $g_{00}=0$ ($|\boldsymbol\omega|=v_F$) and $g^{00}=0$ ($\det M=0$, $|\boldsymbol\vartheta|=v_F$);
the dotted line is the tetrad degeneracy $\det e=0$ for antiparallel $\boldsymbol\omega$ and
$\boldsymbol\vartheta$. Hatching marks the non-Hermitian sectors (III, IV), where $M$ is indefinite.
Arrows show the interface profiles of Secs.~IV\,C ($\boldsymbol\vartheta=0$, $\omega(z)$) and
IV\,D ($\boldsymbol\omega=0$, $\vartheta(z)$) for $\delta=1/2$.
(b) A reflecting wall with normal $\hat n$ exists iff $|\boldsymbol\omega\cdot\hat n|<v_F$,
independently of $\boldsymbol\vartheta$; the hatched region is excluded (only flux-through
identifications remain).}
\label{fig:phase}
\end{figure}

We adopt the sign-consistent material-frame convention
\begin{equation}
\left(e^\mu{}_a\right)
=
\begin{pmatrix}
v_F & -\vartheta_x & -\vartheta_y & -\vartheta_z\\
\omega_x & v_F & 0 & 0\\
\omega_y & 0 & v_F & 0\\
\omega_z & 0 & 0 & v_F
\end{pmatrix}.
\label{eq:isotropic-tetrad-corrected}
\end{equation}
The vectors $\bfw$ and $\bft$ occupy the time--space off-diagonal blocks, and $v_F$ is the isotropic Fermi velocity.
For $\chi=+1$ and $v_*=v_F$, this gives
\begin{equation}
M
=
\Ione-\frac{\bm\sigma\cdot\bft}{v_F},
\qquad
Q
=
v_F\bm\sigma\cdot\bfp
+
(\bfw\cdot\bfp)\Ione.
\label{eq:isotropic-MQ-corrected}
\end{equation}
The Hamiltonian is
\begin{equation}
H_W=M^{-1}Q
=
\frac{K-\ii\Gamma}{1-\beta^2},
\qquad
\beta=\frac{|\bft|}{v_F},
\label{eq:isotropic-H-compact}
\end{equation}
The matrices $K$ and $\Gamma$ are defined below:
\begin{align}
K
&=
\left[
v_F\bm\sigma+(\bfw+\bft)\Ione
\right]\cdot\bfp
+
\frac{
(\bm\sigma\cdot\bft)(\bfw\cdot\bfp)
}{v_F},
\\
\Gamma
&=
\bm\sigma\cdot(\bfp\times\bft).
\end{align}

For the tetrad convention of
Eq.~\eqref{eq:isotropic-tetrad-corrected} we have (see the text after Eq.~\eqref{Dirac action})
\begin{equation}
\begin{aligned}
g^{00} &= v_F^2-\vartheta^2,\\
g_{00} &= \frac{v_F^2-\omega^2}
              {(v_F^2+\boldsymbol\omega\cdot\boldsymbol\vartheta)^2},\\
\det e &= v_F^2(v_F^2+\boldsymbol\omega\cdot\boldsymbol\vartheta),
\end{aligned}
\label{eq:metric-exact}
\end{equation}
where $\omega^2=|\bfw|^2$ and $\vartheta^2=|\bft|^2$ are Euclidean squared norms. The determinant is that of the tetrad matrix, while $g^{00}$ and $g_{00}$ are contravariant and covariant metric components. Consequently,
\begin{align}
\vartheta^2=v_F^2
&\quad\Longleftrightarrow\quad \det M=0,
\\
\omega^2=v_F^2
&\quad\Longleftrightarrow\quad g_{00}=0,
\\
v_F^2+\bfw\cdot\bft=0
&\quad\Longleftrightarrow\quad \det e=0.
\end{align}
Here the three equalities identify different surfaces: singularity of the temporal block $M$, a null surface of $g_{00}$, and degeneracy of the tetrad itself. They should not be conflated.

These are distinct algebraic surfaces (Table \ref{tab:weyl-types} and Fig.~\ref{fig:phase}a). In particular, the sign of $g_{00}$
is fixed by $v_F^2-\omega^2$ whenever the tetrad is nondegenerate; no
collinearity assumption on $\bfw$ and $\bft$ is required.

\begin{table}[t]
\caption{Metric-sign classification of the real isotropic Weyl model
in the chosen material frame
\cite{NissinenVolovik2017,AlisultanovIdrisov2023}.
Here $v_F>0$ and
$v_F^2+\bm{\omega}\cdot\bm{\vartheta}\ne0$.
The transition surfaces $|\bm{\vartheta}|=v_F$ and
$|\bm{\omega}|=v_F$ are excluded.}
\label{tab:weyl-types}

\centering
\begingroup
\renewcommand{\arraystretch}{1.18}
\setlength{\tabcolsep}{4pt}

\begin{ruledtabular}
\begin{tabular}{ccccc}
Type
& \multicolumn{2}{c}{Metric signs}
& \multicolumn{2}{c}{Isotropic conditions} \\
\colrule
I
& $g^{00}>0$ & $g_{00}>0$
& $v_F>|\bm{\vartheta}|$ & $v_F>|\bm{\omega}|$ \\

II
& $g^{00}>0$ & $g_{00}<0$
& $v_F>|\bm{\vartheta}|$ & $v_F<|\bm{\omega}|$ \\

III
& $g^{00}<0$ & $g_{00}>0$
& $v_F<|\bm{\vartheta}|$ & $v_F>|\bm{\omega}|$ \\

IV
& $g^{00}<0$ & $g_{00}<0$
& $v_F<|\bm{\vartheta}|$ & $v_F<|\bm{\omega}|$ \\
\end{tabular}
\end{ruledtabular}

\endgroup
\end{table}

Inequalities involving $v_F$, $|\bfw|$, and $|\bft|$ are the isotropic realization used in the work~\cite{AlisultanovIdrisov2023}.

\subsection{Pseudo-Hermiticity, exact spectrum and branch pairing}
The metric-sign classification above distinguishes the four Weyl sectors, but it does not yet specify the relation between their left and right eigenstates. We therefore examine the temporal block $M$, which enters both the generalized eigenvalue problem and the current-derived pairing in Eqs. (\ref{eq:natural-pairing}) and (\ref{eq:densitized-left-state}). In the constant-tetrad model, this matrix also provides the metric relating the Hamiltonian to its adjoint.
For real constant parameters, $M=M^\dagger$ and $Q=Q^\dagger$.
Therefore
\begin{equation}
H_W^\dagger M=MH_W.
\label{eq:pseudo-Hermiticity}
\end{equation}
The equality is an operator statement only on compatible domains.
When $|\bft|<v_F$, the matrix $M$ is positive definite
\begin{equation}
h_{\rm H}
=
M^{1/2}H_WM^{-1/2}
=
M^{-1/2}QM^{-1/2},
\label{eq:Hermitian-similar}
\end{equation}
where $h_{\rm H}$ is the Hermitian Hamiltonian similar to $H_W$, and $M^{\pm1/2}$ are the positive square root and its inverse, available when $M>0$. Equation~\eqref{eq:pseudo-Hermiticity} is first a relation
between the bulk differential expressions. As an operator
identity it additionally requires a domain preserved by $M$
and by the boundary conditions. Likewise, the similarity
transformation in Eq.~\eqref{eq:Hermitian-similar} assumes
that $M^{\pm1/2}$ preserve the relevant domain. Thus the general constant type-I and type-II
Hamiltonians are quasi-Hermitian \cite{ScholtzGeyerHahne1992,Mostafazadeh2010}.
Under the stated domain assumptions, the positive current metric therefore permits a Hermitian representation in the type-I and type-II sectors. In the type-III and type-IV sectors, $M$ is indefinite, but this does not imply that every eigenvalue is complex. We next determine the real and complex spectral regions explicitly and use the pseudo-Hermiticity relation to construct the corresponding left-right pairs.

To identify these spectral regions, we solve the bulk generalized eigenvalue problem associated with the Hamiltonian~\eqref{eq:isotropic-H-compact}. Define
\begin{equation}
D=1-\beta^2,
\qquad
B(\bfp)=(\bfw+\bft)\cdot\bfp .
\label{eq:spectrum-DB}
\end{equation}
The eigenvalue equation
$\det[Q(\bfp)-EM]=0$ gives
\begin{equation}
E_\pm(\bfp)
=
\frac{B(\bfp)\pm\sqrt{\Delta(\bfp)}}{D},
\label{eq:exact-spectrum}
\end{equation}
$E_+$ and $E_-$ are the two energy branches of the $2\times2$ generalized eigenvalue problem. The square root is chosen consistently on each connected spectral region and
\begin{equation}
\Delta(\bfp)
=
B^2(\bfp)
+
D\left[
v_F^2p^2-(\bfw\cdot\bfp)^2
\right].
\label{eq:discriminant}
\end{equation}
For $D<0$, the two branches are real where $\Delta>0$ and form a
complex-conjugate pair where $\Delta<0$.

The pseudo-Hermiticity relation~\eqref{eq:pseudo-Hermiticity} implies
\begin{equation}
(E_n-E_m^*)R_m^\dagger M R_n=0.
\label{eq:M-orthogonality}
\end{equation}
$R_n$ is a right eigenvector of energy $E_n$ and $R_m^\dagger M$ supplies the associated metric pairing. The indices $m,n$ label spectral branches or levels. Consequently, for a complex eigenvalue,
\begin{equation}
R_n^\dagger M R_n=0.
\label{eq:complex-null-norm}
\end{equation}
Complex-energy right eigenvector is null with respect to the same-branch $M$ metric. This does not mean that the spinor itself vanishes.

If $E_-=E_+^*$, the corresponding left covectors can be chosen as
\begin{equation}
\langle L_+|
=
\mathcal N_+\langle R_-|M,
\qquad
\langle L_-|
=
\mathcal N_-\langle R_+|M.
\label{eq:complex-branch-pairing}
\end{equation}
Here $L_\pm$ are left covectors, $R_\pm$ are right eigenvectors, and $\mathcal N_\pm$ are nonzero normalization constants chosen so that the cross-branch overlaps have the desired normalization.
At $\Delta(\bfp)=0$ the two eigenvalues coalesce. The
simple biorthogonal normalization used in the main virial
identity can then become singular. We therefore restrict
the eigenvector formulation in the main text to
$\Delta\neq0$; the rank and Jordan structure of the
transition matrix require a separate analysis
\cite{KawabataEtAl2019,BergholtzBudichKunst2021,MatsushitaEtAl2019}. The complex sector requires cross-branch rather than same-branch
pairing \cite{AlisultanovIdrisov2023}.

\subsection{Virial identities in the four constant-tetrad sectors}
\label{sec:four-type-virial}

We now write the VT for each Weyl type. Let
\begin{equation}
 H^{(\tau)}=H_W^{(\tau)}+U(\bfr),
 \qquad
 \tau={\rm I,II,III,IV},
\label{eq:Htau-with-U-clean}
\end{equation} 
Since the tetrad is constant, $x^k\partial_kH_W^{(\tau)}=0$, and the common virial identity is
\begin{equation}
 \left\langle H_W^{(\tau)}\right\rangle_{\rm LR}
 =\left\langle x^k\partial_kU\right\rangle_{\rm LR}
 +\mathcal D_G^{(\tau)}.
\label{eq:constant-tetrad-U-general-clean}
\end{equation}
$\mathcal D_G^{(\tau)}$ is the domain defect in type $\tau$
\begin{equation}
\mathcal D_G^{(\tau)}=
\begin{cases}
 \mathcal S_{\partial\Sigma}^{(\tau)},
 &\\[1mm]
 \mathcal C_\Lambda^{(\tau)}.
\end{cases}
\label{eq:DG-types-clean}
\end{equation}

For an eigenstate of the full Hamiltonian,
\begin{equation}
 E_n^{(\tau)}
 =\left\langle U+x^k\partial_kU\right\rangle_{{\rm LR},n}
 +\mathcal D_{G,n}^{(\tau)},
\label{eq:total-energy-U-general-clean}
\end{equation}
where $E_n^{(\tau)}$ is the full energy of level $n$. 

For a homogeneous potential $U(\lambda\bfr)=\lambda^\alpha U(\bfr)$,
\begin{equation}
E_n^{(\tau)}
 =\left\langle U+\alpha U\right\rangle_{{\rm LR},n}
 +\mathcal D_{G,n}^{(\tau)}.
\label{eq:homogeneous-U-virial-clean}
\end{equation}
For radial potentials, $\mathbf{r}\cdot\nabla U(r)=r\,\mathrm{d}U/\mathrm{d}r$.
Examples are summarized in Table~\ref{tab:radial-virial-examples}.
\begin{table}[t]
\caption{Radial potentials and their dilation derivatives
$\mathbf{r}\cdot\nabla U(r)=r\,\mathrm{d}U/\mathrm{d}r$ for
$r=|\mathbf{r}|>0$. All parameters are held fixed when differentiating.
In each row, $U$ denotes the potential in the first column.}
\label{tab:radial-virial-examples}

\centering
\begingroup
\renewcommand{\arraystretch}{1.45}
\setlength{\tabcolsep}{12pt}

\begin{ruledtabular}
\begin{tabular}{cc}
$U(r)$ & $\mathbf{r}\cdot\nabla U(r)$ \\
\colrule
$\gamma/r$
& $-U$ \\

$\kappa r$
& $U$ \\

$\tfrac{1}{2}\kappa r^2$
& $2U$ \\

$\lambda r^\alpha$
& $\alpha U$ \\

$\gamma\,\mathrm{e}^{-\mu r}/r$
& $-(1+\mu r)U$ \\
\end{tabular}
\end{ruledtabular}

\endgroup
\end{table}
For the Coulomb row, $\alpha=-1$, the identity reduces to
$E=\mathcal D_G$. The spectrum of the scale-invariant problem is fixed
entirely by the domain defect, in line with the known cutoff
sensitivity of supercritical Coulomb states in Dirac materials
\cite{Sokolik2016,ShytovKatsnelsonLevitov2007,%
PereiraNilssonCastroNeto2007,WangEtAl2013}

\section{Applications}
\label{sec:applications}
We now examine these contributions in concrete physical settings. A periodic box provides a simple illustration of the finite-size scaling of energy levels, whereas a slab with reflecting boundaries allows the surface contribution to be evaluated directly from exact eigenfunctions. We then investigate how the admissibility of such boundary conditions depends on the tilt of the Weyl cone. Finally, spatially varying coefficients are considered to illustrate the bulk dilation response of the Hamiltonian.
\subsection{Finite-size Weyl modes: type-II confinement obstruction}
\label{sec:slab}

Consider first an untilted Weyl Hamiltonian in a cubic box of side $L$
with periodic identification. Restoring $\hbar$, its eigenvalues are
\begin{equation}
E_{s,\mathbf n}(L)=s\hbar v_F\frac{2\pi}{L}|\mathbf n|,~ s=\pm1,~ \mathbf n\in\mathbb Z^3,
\label{eq:box-spectrum}
\end{equation}
Here $s=\pm1$ labels the positive- and negative-energy Weyl branches and $\mathbf n\in\mathbb Z^3$ labels the periodic momentum mode $\bfp=2\pi\hbar\mathbf n/L$ so that
\begin{equation}
-L\frac{\partial E_{s,\mathbf n}}{\partial L}=E_{s,\mathbf n}.
\label{eq:box-scaling}
\end{equation}
The identity expresses the $L^{-1}$ scaling of a massless finite-size level. 

Because the dilation generator does not preserve the periodic domain,
Eq.~\eqref{eq:box-scaling} is a size-response statement rather than the
flux of a physical wall. We now construct the wall realization
explicitly, verify the constant-tetrad identity
\eqref{eq:homogeneous-U-virial-clean} (at $U=0$) at the level of wavefunctions,
and show that the existence of a wall is itself type dependent.

We take the slab $0\le z\le L$, translationally invariant in the
transverse directions, and restrict to the normal-incidence sector
$\bfp_\perp=0$. The relevant generator is the axial dilation
\begin{equation}
G_z=-\ii\left(z\partial_z+\tfrac12\right),
\label{eq:slab-Gz}
\end{equation}
The axial specialization of the boundary contribution of
Appendix~\ref{app:boundary-finite-size} reads (we set $\hbar=1$ until
final estimates)
\begin{equation}
\mathcal S^{z}_{\Delta}
=-\frac{\ii}{N_{LR}}
\Bigl[\Psi_L^\dagger A^z
\bigl(z\partial_z+\tfrac12\bigr)\Psi_R\Bigr]_{z=0}^{z=L}.
\label{eq:slab-surface-def}
\end{equation}
Here $\mathcal S_\Delta^z$ is the axial boundary defect on the interval $\Delta=[0,L]$, $A^z$ is the normal velocity matrix.
For constant coefficients $[H,G_z]=-\ii H$, so for $U=0$ the stationary
identity is $E_n=\mathcal S^{z}_{\Delta,n}$.

\subsubsection{Type I: chiral-bag walls and an exact check}

For $\bfw=\bft=0$ the normal-incidence ($\mathbf{p}_{\perp}=0$) operator is $H=v_F\sigma_zp_z$. Because \(A^z=v_F\sigma_z\), the wall form is \(-i v_F(|\psi_+|^2-|\psi_-|^2)\), as follows from \(\Psi^\dagger\sigma_z\Psi=|\psi_+|^2-|\psi_-|^2\) in the \(\sigma_z\) eigenbasis (see Eq.~\eqref{eq:green-identity-app}). Vanishing of this form, required for self-adjointness of the wall problem, fixes the modulus equality \(|\psi_+|=|\psi_-|\) and leaves the relative phase free, which yields the two-parameter chiral-bag family
\begin{equation}
\psi_-(0)=e^{\ii\alpha}\psi_+(0),\qquad
\psi_-(L)=e^{\ii\beta}\psi_+(L),
\label{eq:slab-bag-bc}
\end{equation}
the interval version of the one-parameter-per-surface self-adjoint
extensions of Refs.~\cite{SeradjehVennettilli2018,BurrelloEtAl2019}. Here $\alpha,\beta$ are independent real boundary phases.
The eigenfunctions are counterpropagating plane waves
$\psi_+=a\,e^{\ii Ez/v_F}$, $\psi_-=b\,e^{-\ii Ez/v_F}$ with
$b=e^{\ii\alpha}a$, and the condition at $z=L$ gives the exact spectrum
\begin{equation}
E_n=\frac{v_F}{L}\bigl(\pi n+\theta\bigr),~
\theta=\tfrac12(\alpha-\beta),~ n\in\mathbb Z .
\label{eq:slab-spectrum-I}
\end{equation}
Here $\theta$ is the net boundary phase shift. 
Direct evaluation of Eq.~\eqref{eq:slab-surface-def} is elementary:
$|a|=|b|$ makes $|\psi_+|^2-|\psi_-|^2$ vanish pointwise, so the
$\tfrac12$ term of $G_z$ cancels, while
$\psi_+^{*}\partial_z\psi_+-\psi_-^{*}\partial_z\psi_-
=\ii(E_n/v_F)\bigl(|a|^2+|b|^2\bigr)$ is constant. With
$N=\int_0^L(|\psi_+|^2+|\psi_-|^2)\,\dd z=(|a|^2+|b|^2)L$,
\begin{equation}
\mathcal S^{z}_{\Delta,n}
=-\frac{\ii v_F}{N}
\Bigl[\,\ii\,\frac{E_n}{v_F}\bigl(|a|^2+|b|^2\bigr)\,z\Bigr]_{0}^{L}
=E_n.
\label{eq:slab-check-I}
\end{equation}
The endpoint evaluation proves that the boundary defect equals the level energy.
This verifies $E^{(\mathrm I)}_n=\mathcal D^{(\mathrm I)}_{G,n}$ of
\eqref{eq:homogeneous-U-virial-clean} (at $U=0$) at the wavefunction level.
The origin of the nonzero defect is transparent: $G_z\Psi_R$ violates
the wall condition \eqref{eq:slab-bag-bc} at $z=L$ unless $E_n=0$.
Since $\alpha,\beta$ are dimensionless, the boundary conditions are
scale covariant and
Eqs.~\eqref{eq:E-R-scale-app}--\eqref{eq:S-equals-E-app} hold with
$R\to L$. The wall realization also carries the mechanical content
absent from the ring: the axial force per mode on the walls is
$F_n=-\partial E_n/\partial L=E_n/L$, the slab analog of the
massless-Dirac pressure relation of Ref.~\cite{Sokolik2020}. The family \eqref{eq:slab-bag-bc} and the linear spectrum 
\eqref{eq:slab-spectrum-I} are consistent with the standard
confined-massless-Dirac results: Eq.~\eqref{eq:slab-bag-bc} is the
one-dimensional counterpart of the MIT-bag and infinite-mass
conditions \cite{ChodosEtAl1974,BerryMondragon1987} and of the
graphene boundary classification of Ref.~\cite{AkhmerovBeenakker2008},
with $\theta=\pi/2$ reproducing the half-integer infinite-mass spectrum 
and $\theta=0$ the zero-mode case. The exact equality
\eqref{eq:slab-check-I} is then the sharpest form of the observation
of Refs.~\cite{March1953,EsteveFalcetoGiri2012} that the Dirac virial
surface term cannot be discarded: for a confined massless mode it is
not a correction but the entire eigenvalue.
\subsubsection{General type I: quasi-Hermitian spectrum and the
current-derived pairing}

Now let $\bfw=0$ and $\bft=\vartheta\,\hat{\mathbf x}$
with $\beta=\vartheta/v_F<1$. From Eq.~\eqref{eq:isotropic-H-compact},
$M=\Ione-\beta\sigma_x$ and $Q=v_F\sigma_zp_z$, so
\begin{equation}
A^z=M^{-1}v_F\sigma_z
=\frac{v_F}{1-\beta^2}\bigl(\sigma_z-\ii\beta\sigma_y\bigr)
\label{eq:slab-Az-tilt}
\end{equation}
is non-Hermitian (pseudo-Hermitian in this case) in the flat inner product (see Eq.~\eqref{eq:isotropic-H-compact}). Because $\sigma_z$
anticommutes with the $\sigma_x$ content of $M$,
\begin{equation}
M^{-1/2}\sigma_z M^{-1/2}
=\sigma_z\,(\bar{M}M)^{-1/2}
=\frac{\sigma_z}{\sqrt{1-\beta^2}},
\label{eq:slab-similarity}
\end{equation}
where $\bar M=\Ione+\beta\sigma_x$. The transformed spinor introduced below is denoted by $\Phi$ locally,
so $\Phi=M^{1/2}\phi$ obeys the manifestly Hermitian problem
$h\Phi=E\Phi$ with $h=\tilde v\,\sigma_zp_z$ and the effective velocity $\tilde v=v_F/\sqrt{1-\beta^2}$. Imposing the bag conditions
\eqref{eq:slab-bag-bc} on $\Phi$ gives
\begin{equation}
E_n=\frac{v_F}{L\sqrt{1-\beta^2}}\,\bigl(\pi n+\theta\bigr),
\label{eq:slab-spectrum-quasi}
\end{equation}
real for all $n$, as required by quasi-Hermiticity with $M>0$
(Eq.~\eqref{eq:pseudo-Hermiticity}). Here $\tilde v=v_F/\sqrt{1-\beta^2}$ is the effective Hermitian velocity. The enhancement diverges as the temporal block approaches singularity. The left objects are fixed by the construction of Sec.~II rather than chosen: the left pencil row may be
taken as $\eta^\dagger=\phi^\dagger$, so that
$N_{LR}=\sqrt{-g}\int\phi^\dagger M\phi\,\dd z
=\sqrt{-g}\int\Phi^\dagger\Phi\,\dd z>0$ and, using
$\Psi_L^\dagger A^z=v_F\sqrt{-g}\eta^\dagger MM^{-1}\sigma_z
=v_F\sqrt{-g}\eta^\dagger \sigma_z$,
\begin{equation}
\Psi_L^\dagger A^z\Psi_R
=\sqrt{-g}\tilde v\,\Phi^\dagger\sigma_z\Phi .
\label{eq:slab-flux-quasi}
\end{equation}
Here $\Phi=M^{1/2}\phi$ is the transformed Hermitian spinor. The computation \eqref{eq:slab-check-I} therefore carries over
verbatim, $\mathcal S^{z}_{\Delta,n}=E_n$. Two features deserve emphasis. First,
the finite-size level spacing is enhanced by $(1-\beta^2)^{-1/2}$.
Second, the decomposition of the stationary identity into a bulk
scale derivative plus a pure boundary defect holds only for the
current-derived pairing; with the flat pairing $\phi^\dagger\phi$ the
integration by parts against the left equation leaves an uncancelled
volume remainder. The weight $M$ in the pairing is structural, not a
normalization convention. Both features are consistent with, and sharpen, the general
non-Hermitian framework. The reality of
\eqref{eq:slab-spectrum-quasi}
realize the positive-metric theorems of
Refs.~\cite{ScholtzGeyerHahne1992,Mostafazadeh2010} in a finite
geometry, while the failure of the flat pairing is the solvable
counterpart of the modified expectation values required by the
biorthogonal virial and Hellmann--Feynman relations of
Refs.~\cite{Brody2014,HajongModakMandal2024}. 

\subsubsection{Type II along the tilt}

For $\bft=0$ and $\bfw=\omega\hat{\mathbf z}$ with $\omega>v_F$,
\begin{equation}
A^z=v_F\sigma_z+\omega\Ione.
\label{eq:slab-Az-II}
\end{equation}
Positivity of both $\omega\pm v_F$ means that both characteristic modes propagate in the same direction (this is the unique feature of type-II Weyl semimetals). The wall
form $-\ii\,\Phi^\dagger A^z\Psi$ is then a definite sesquilinear form
and no nontrivial local condition annihilates it. More generally, for a wall with
unit normal $\hat{\mathbf n}$ the relevant matrix is
$A^in_i=v_F\,\bfsigma\!\cdot\!\hat{\mathbf n}
+\bfw\!\cdot\!\hat{\mathbf n}$, which is indefinite if and only
if
\begin{equation}
|\bfw\cdot\hat{\mathbf n}|<v_F,
\label{eq:slab-wall-criterion}
\end{equation}
This reproduces the single-node boundary criterion of
Hashimoto and Matsuo \cite{HashMat2020}, with
$\alpha_3=\bfw\cdot\hat{\mathbf n}/v_F$ when the third axis is chosen
along the wall normal. Here $\hat{\mathbf n}$ is the outward unit
normal, and $\bft=0$ as assumed in this subsection. The critical case
$|\bfw\cdot\hat{\mathbf n}|=v_F$, where the normal matrix is singular,
is excluded from this nondegenerate boundary analysis.
We use the established criterion to select the admissible
reflecting-wall domains in the virial problem.
Along the tilt axis, self-adjoint realizations on the interval do
exist, but they are current-transmitting endpoint identifications:
\begin{equation}
\Psi(L)=U\Psi(0),\qquad U^\dagger A^zU=A^z ,
\label{eq:slab-typeII-U}
\end{equation}
Here $U$ is a boundary-identification matrix. The condition $U^\dagger A^zU=A^z$ preserves the flux form at the identified endpoints. $U=(A^z)^{-1/2}V(A^z)^{1/2}$ with $V\in U(2)$; for diagonal
$U=\operatorname{diag}(e^{\ii\varphi_+},e^{\ii\varphi_-})$ the two
chiral branches are
\begin{equation}
E^{(s)}_n=\frac{\omega+s\,v_F}{L}\,\bigl(2\pi n+\varphi_s\bigr),
\qquad s=\pm1,
\label{eq:slab-typeII-spectrum}
\end{equation}
each again obeying $-L\,\partial_LE=E$. The group symbol $U(2)$ used above denotes the unitary group. The periodic box of
Eq.~\eqref{eq:box-spectrum} is the $U=\Ione$ member of this family and
exists in all four sectors; the reflecting-wall realization of the
domain defect exists only where Eq.~\eqref{eq:slab-wall-criterion}
holds. 

Summarizing, the type-II Weyl node exhibits an interesting feature in terms of the virial anomaly. The domain defect \(\mathcal{D}_G\) in~\eqref{eq44main} is direction-resolved: it depends not on the node alone but on the surface orientation. For a wall normal with \(|\boldsymbol{\omega}\cdot\hat{\mathbf{n}}| < v_F\) a reflecting wall exists and \(\mathcal{D}_G = \mathcal{S}_{\partial\Sigma}\) \eqref{eq:slab-surface-def}; inside the tilt cone \(|\boldsymbol{\omega}\cdot\hat{\mathbf{n}}| \geq v_F\) no wall exists, only flow-through identifications~\eqref{eq:slab-typeII-U} remain, and \(\mathcal{D}_G\) takes the size-response form \eqref{eq:S-R-derivative-app}. The virial balance~\eqref{eq44main} holds in both cases — only the anomaly term changes character. This is the finite-geometry counterpart of the
one-way character of a type-I/type-II horizon
\cite{Volovik2016BH,DeBeuleEtAl2021} analyzed in
Sec.~\ref{sec:horizon-example}. 

\subsubsection{Type III}

Finally, continuing the transverse
tilt of Eq.~\eqref{eq:slab-Az-tilt} to $\beta>1$ (type III) gives
$(A^z)^2=v_F^2(1-\beta^2)^{-1}\Ione<0$, so that \(\operatorname{spec} A^z = \pm i v_F/\sqrt{\beta^2-1}\): the normal modes are evanescent rather than propagating, and the spectrum comes in complex-conjugate pairs, consistent with \(\Delta<0\) in Eq.~\eqref{eq:discriminant}. A
wall problem in that sector is intrinsically biorthogonal, with the
cross-branch pairing of Eq.~\eqref{eq:complex-branch-pairing}, and is
left for future work.
The criterion \eqref{eq:slab-wall-criterion} is the operator-theoretic
form of the band-structure definition of a type-II node - both
branches dispersing in the same sense along the tilt
\cite{SoluyanovEtAl2015} - and a direction-resolved refinement of
the metric condition $g_{00}<0$ of Sec.~III\,A. Its physical content
matches the analog-horizon picture in which the overtilted region
traps comoving states
\cite{Volovik2016BH,VolovikZhang2017,KedemEtAl2020}: within a single
node the type-II region cannot return normal-incidence flux, just as
no upstream propagation exists in the supersonic region of an
acoustic horizon \cite{Unruh1981}. Real type-II crystals nevertheless
possess surfaces because the lattice balances the velocities globally
\cite{NielsenNinomiya1983}; reflection at a surface violating
Eq.~\eqref{eq:slab-wall-criterion} is therefore necessarily internode
or involves remote bands, which gives the node-mixing caveat below a
quantitative content: quasiparticle-interference maps at such
surfaces should be dominated by internode wavevectors.
A microscopic surface of a Weyl crystal can mix distinct Weyl nodes.
Consequently, the one-node continuum boundary conditions used here are
node-resolved identities rather than universal crystal boundary
conditions \cite{SeradjehVennettilli2018,BurrelloEtAl2019}.

\subsection{Smooth type-I--type-II tilt interface}
\label{sec:horizon-example}

The reflecting-wall analysis of Sec.~\ref{sec:slab} concerns the normal-current form of a single Weyl node. We now examine a smooth type-I-type-II transition at normal incidence, using a formally Hermitian differential expression and keeping its boundary terms explicit. This permits a comparison between the virial response and the Hawking scale of the dispersive scattering problem of Ref.~\cite{DeBeuleEtAl2021}.

We consider the Hamiltonian
\begin{equation}
H_{\rm hor}
=
\chi v_F\sigma_zp_z
+
\frac12\{V(z),p_z\},
\label{eq:horizon-H}
\end{equation}
which models normal incidence on a smooth type-I–type-II interface: the first term is the untilted Weyl kinetic operator, and the second is the tilt term written in symmetrized form. Here $\chi=\pm1$ is chirality, $V(z)$ is a position-dependent tilt velocity. The smooth tilt profile
\begin{equation}
V(z)
=
v_F\left[
1+\delta\tanh\left(\frac{z}{\ell}\right)
\right],~0<\delta<1.
\label{eq:horizon-profile}
\end{equation}
Here $\delta$ is the dimensionless tilt contrast and $\ell$ is the interface width. The limits $z\to-\infty$ and $z\to+\infty$ give under- and overtilted regions, respectively.

The symmetrized tilt term is
\begin{equation}
\frac12\{V,p_z\}
=
V(z)p_z-\frac{\ii\hbar}{2}V'(z).
\label{eq:horizon-hermiticity-term}
\end{equation}
Here $V'(z)=\dd V/\dd z$. 
The left asymptotic region is type I, the right asymptotic region is type II,
and the artificial horizon is at $z=0$, where $V(0)=v_F$. The local slope is
\begin{equation}
\kappa
\equiv
V'(0)
=
\frac{v_F\delta}{\ell}.
\label{eq:horizon-slope}
\end{equation}
Here $\kappa=V'(0)$ is the local velocity gradient at the horizon and has dimensions of inverse time. 
For a dilation along the inhomogeneous direction $G_z=\frac12(zp_z+p_zz)$, the axial specialization gives
\begin{equation}
\langle H_{\rm hor}\rangle
=\left\langle\frac12\{zV'(z),p_z\}\right\rangle
+\mathcal D_{G_z}.
\label{eq:horizon-virial}
\end{equation}
Here $\mathcal D_{G_z}$ denotes the complete axial boundary (and interface)
contribution. Near the linear horizon, the Taylor expansion of
Eq.~\eqref{eq:horizon-profile} is
\begin{equation}
V(z)
=
v_F+\kappa z
-\frac{\kappa}{3\ell^2}z^3
+
O\!\left(\frac{\kappa z^5}{\ell^4}\right).
\label{eq:horizon-taylor-corrected}
\end{equation}
Consequently,

\begin{equation}
\frac12\{zV'(z),p_z\}
\approx
\kappa G_z
-\frac{\kappa}{2\ell^2}\{z^3,p_z\}.
\label{eq:horizon-linear-virial-corrected}
\end{equation}
The term $\kappa G_z$ is the linear-horizon contribution, while the remaining terms quantify interface-width corrections.

In the horizon channel $\chi s=-1$, where $s=\pm1$ is the
$\sigma_z$ eigenvalue, the total velocity is
$v_{\rm tot}=V-v_F=\kappa\ell\tanh(z/\ell)$.
For real $E$, the symmetrized stationary equation gives
\begin{align}
H_{\rm hor}\Psi
&=-i\hbar\left(v_{\rm tot}\partial_z+\frac{V'}2\right)\Psi
=E\Psi,\nonumber\\
\Psi(z)
&=\frac{c_\pm}{\sqrt{|v_{\rm tot}(z)|}}
 |\sinh(z/\ell)|^{iE/(\hbar\kappa)}.
\label{pair:ii:state}
\end{align}
The constants $c_+$ and $c_-$ refer to the positive and negative
half-lines; the fixed unit spinor is suppressed. Its logarithmically divergent norm at the horizon
requires a specified normalization region. We retain the exterior
intervals $[-Z,-z_0]\cup[z_0,Z]$, with $0<z_0<Z$, and use
\begin{align}
N&=\left(\int_{-Z}^{-z_0}+\int_{z_0}^{Z}\right)
\Psi^\dagger\Psi\,dz\nonumber\\
&=\frac{|c_+|^2+|c_-|^2}{\kappa}
\ln\frac{\sinh(Z/\ell)}{\sinh(z_0/\ell)}.
\label{pair:ii:norm}
\end{align}
The horizon remains at $z=0$. $z_0$ is the excision distance and $Z$ fixes the normalization window. These endpoints are not assumed to be reflecting walls. The relation between $c_+$ and
$c_-$ would require a specified completion through the excluded
strip.

With $G_z=-i\hbar(z\partial_z+1/2)$, direct substitution yields
\begin{equation}
\Psi^\dagger v_{\rm tot}G_z\Psi
=\left[Ez+\frac{i\hbar}{2}(zV'-v_{\rm tot})\right]
\Psi^\dagger\Psi.
\label{pair:ii:flux}
\end{equation}
Differentiating this expression and using the stationary equation
also gives the local identity
\begin{equation}
E\Psi^\dagger\Psi=\Psi^\dagger\frac12\{zV',p_z\}\Psi+\partial_z(\Psi^\dagger v_{\rm tot}G_z\Psi).
\label{pair:ii:local-balance}
\end{equation}
We preserve the original orientation of the horizon bracket,
\begin{equation}
\mathcal{D}_{G_z}^{\rm hor}
=\frac{[\Psi^\dagger A^zG_z\Psi]_{-z_0}^{+z_0}}{N}
=\frac{[\Psi^\dagger v_{\rm tot}G_z\Psi]_{-z_0}^{+z_0}}{N},
\label{pair:ii:hor}
\end{equation}
where $A^z$ acts as $v_{\rm tot}$ in the selected channel.
The complete boundary term and the axial virial identity are
\begin{align}
\mathcal{D}_{G_z}
&=\frac{[\Psi^\dagger v_{\rm tot}G_z\Psi]_{-Z}^{+Z}}{N}
-\mathcal{D}_{G_z}^{\rm hor},\nonumber\\
E&=\left\langle\frac12\{zV',p_z\}\right\rangle+\mathcal{D}_{G_z}.
\label{pair:ii:balance}
\end{align}
The minus sign follows from the orientation of the two inner endpoints.
Every term uses the same $N$, and each bracket denotes endpoint values
only. This explicit boundary accounting implements the domain-sensitive
virial mechanism discussed in Ref.~\cite{EsteveFalcetoGiri2012}.

For the full smooth profile one obtains
\begin{gather}
\mathcal{D}_{G_z}^{\rm hor}=\frac{E(z_0/\ell)\coth(z_0/\ell)}
{\ln[\sinh(Z/\ell)/\sinh(z_0/\ell)]}+\nonumber\\
+\frac{i\hbar\kappa}
{2\ln[\sinh(Z/\ell)/\sinh(z_0/\ell)]}
\left[\frac{2z_0/\ell}{\sinh(2z_0/\ell)}-1\right].
\label{pair:ii:tanh}
\end{gather}
The outer bracket follows by replacing $z_0$ with $Z$ in the
numerators only. For real $E$, the imaginary part of the complete
$\mathcal D_{G_z}$ is compensated by the imaginary part of the
bulk expectation in Eq.~\eqref{pair:ii:balance}. A complex bracket
for a window-normalized state therefore does not by itself establish
a complex energy or a non-self-adjoint global Hamiltonian.

For the exactly linear profile $v_{\rm tot}=\kappa z$, one has
$H_{\rm hor}=\kappa G_z$ in this channel, and the inner and outer
brackets coincide:
\begin{equation}
D_{G_z}^{\rm hor}=\frac{E}{\ln(Z/z_0)},\qquad D_{G_z}=0.
\label{pair:ii:linear}
\end{equation}
If $k_{\max}$ bounds the local phase wave number
$|E/(\hbar v_{\rm tot})|$, the linear prescription
$z_0=|E|/(\hbar\kappa k_{\max})<Z$ gives
\begin{equation}
D_{G_z}^{\rm hor}
=\frac{E}{\ln(\hbar\kappa k_{\max}Z/|E|)}
\longrightarrow0,~(E\to0,\ E\ne0).
\label{pair:ii:low-energy}
\end{equation}
For the full smooth profile the same phase criterion gives
\begin{equation}
\begin{aligned}
z_0&=\ell\,\operatorname{artanh}
 \frac{|E|}{\hbar\kappa\ell k_{\max}},\\
0&<\frac{|E|}{\hbar\kappa\ell k_{\max}}<\tanh(Z/\ell).
\end{aligned}
\label{pair:ii:smooth-cutoff}
\end{equation}
At fixed $Z,\ell,\kappa,k_{\max}$, this prescription also gives
$\mathcal D_{G_z}^{\rm hor}\to0$ as $E\to0$ through nonzero energies.
It is a local exterior regularization, not an exact momentum-space
projector. At fixed $z_0,Z$, by contrast,
Eq.~\eqref{pair:ii:tanh} generally retains an imaginary part in
that energy limit. The exactly linear result approximates the
whole normalization window of the smooth problem only when
$Z/\ell\ll1$. In an infinite system the entire domain defect \(\mathcal{D}_{G_z}\) vanishes, including the contribution associated with the horizon. Once a consistent regularization of the horizon is adopted, the virial identity reduces to a purely bulk relation between the energy and the expectation value of the tilt-gradient term, with no residual surface anomaly generated by the type-I–type-II interface.

The virial identity thus relates the energy, the tilt-gradient
expectation, and the complete boundary contribution
$\mathcal D_{G_z}$. Its inner bracket
$\mathcal D_{G_z}^{\rm hor}$ depends on the profile and the
normalization prescription, and is not fixed by $\kappa$ alone.
The thermal probabilities below are a separate scattering result
of the dispersive model of Ref.~\cite{DeBeuleEtAl2021}.
For its slowly varying horizon and low-energy counterpropagating
channels,

\begin{equation}
T_{1,2}(\varepsilon)
=
\frac{1}{
1+\exp\left[
\pm2\pi\varepsilon/(\hbar\kappa)
\right]
},
\label{eq:horizon-transmission}
\end{equation}
where $\varepsilon$ is measured from the Weyl node. The associated
effective temperature is
\begin{equation}
k_BT_H=\frac{\hbar|\kappa|}{2\pi}.
\label{eq:Hawking-scale}
\end{equation}
For the chosen orientation $\kappa>0$ and real $E$, the imaginary
part of Eq.~\eqref{pair:ii:tanh} can therefore be rewritten as
\begin{equation}
\begin{aligned}
\operatorname{Im}\mathcal D_{G_z}^{\rm hor}
={}&\frac{\pi k_BT_H}{\ln[\sinh(Z/\ell)/\sinh(z_0/\ell)]}\\
&\times\left[\frac{2z_0/\ell}{\sinh(2z_0/\ell)}-1\right].
\end{aligned}
\label{pair:ii:hawking-reparametrization}
\end{equation}
This is a reparametrization of the boundary calculation: the
coefficient depends on the cutoff and the normalization geometry.
This scattering scale is unchanged by the corrected boundary
accounting. At fixed $z_0,Z$, $\kappa$ cancels from the exactly
linear bracket in Eq.~\eqref{pair:ii:linear}. Under the particular
phase-cutoff prescription it instead enters the logarithm in
Eq.~\eqref{pair:ii:low-energy}. Neither result supplies a universal
relation between $\mathcal D_{G_z}^{\rm hor}$ and $T_H$.

As an illustrative scale estimate, $v_F=3.0\times10^5\,{\rm m\,s^{-1}}$,
$\delta=0.5$, and $\ell=50\,{\rm nm}$ give
$\kappa=3.0\times10^{12}\,{\rm s^{-1}}$,
$T_H\simeq3.65\,{\rm K}$, and $k_BT_H\simeq0.314\,{\rm meV}$.
These values are model estimates.

The absence of a local reflecting wall along the type-II axis
concerns the normal-current form of the first-order model.
The Hawking-like probabilities in
Eq.~\eqref{eq:horizon-transmission} concern the additional
counterpropagating channels and their scattering matching.
In the slowly varying limit the copropagating channel remains
perfectly transmitted \cite{DeBeuleEtAl2021}.

\subsection{Smooth type-I–type-III tilt interface}
\label{sec:type13-interface}
We apply the same sequence of stationary, boundary, and virial
calculations to a transition in the temporal block. At zero tangential
momentum, with the temporal tilt along $x$ and the interface normal
along $z$, retain
\begin{equation}
\begin{aligned}
Q\varphi_E&=EM(z)\varphi_E,\qquad Q=-i\hbar B\partial_z,\\
B&=v_F\sigma_z,\qquad M(z)=I_2-\beta(z)\sigma_x,\\
\beta(z)&=1+\delta\tanh\frac{z-a}{\ell},
\qquad 0<\delta<1,\quad \ell>0.
\end{aligned}
\label{pair:iii:pencil}
\end{equation}
This profile connects types I and III in the temporal-tetrad
classification of Refs.~\cite{NissinenVolovik2017,AlisultanovIdrisov2023}.
The exact spatial equation and the local constant-coefficient
dispersion are
\begin{equation}
\begin{aligned}
\varphi_E'&=\frac{iE}{\hbar v_F}
(\sigma_z-i\beta\sigma_y)\varphi_E,\\
k_z^2&=\frac{E^2}{\hbar^2v_F^2}(1-\beta^2).
\end{aligned}
\label{pair:iii:spatial}
\end{equation}
Although $M(a)$ is singular, the spatial equation remains regular
at $\beta(a)=1$, where the local $k_z$ vanishes. For prescribed real
$E>0$ on the infinite line, the decaying type-III branch has zero
normal current. Current conservation therefore gives $|r(E)|^2=1$
with equal-flux normalization. The reflection phase can depend on $\ell$, while the
right-asymptotic amplitude-decay length is
\begin{equation}
\xi(E)=\frac{\hbar v_F}{E\sqrt{\delta(2+\delta)}}.
\label{pair:iii:decay}
\end{equation}
Thus $\xi\to\infty$ as $E\to0^+$, with unit reflection at every
$E>0$; at exactly zero energy there is no nonzero solution decaying
at right infinity. This scattering calculation identifies the
evanescent branch and its flux. Normalized virial averages require
a separate finite-system prescription.

On $0\le z\le L$, with $0<a<L$, retain the fixed endpoint lines
$\mathcal L_j=\operatorname{span}\{u_j\}$, $u_j^\dagger Bu_j=0$
for $j=0,L$, and an isolated algebraically simple eigenvalue with
$N_E\ne0$.
The right field and the pencil-dual field belong to the same line
at each endpoint. Using the original pairing,
\begin{equation}
\begin{aligned}
i\hbar(\eta_E^\dagger)'B&=E\eta_E^\dagger M,\\
\rho_E&=\eta_E^\dagger M\varphi_E,\qquad
j_E=\eta_E^\dagger B\varphi_E,\\
N_E&=\int_0^L\rho_E\,dz\ne0,
\end{aligned}
\label{pair:iii:pairing}
\end{equation}
The constant tetrad volume factor cancels in normalized ratios.
For real $E$, choose $\eta_E=\varphi_E$. For nonreal $E$, choose
$\eta_E=\varphi_{E^*}$. The latter is the eigenfunction at the
conjugate energy, not componentwise conjugation of $\varphi_E$.
Indeed, the same-state $M$ norm vanishes for nonreal eigenvalues
under these endpoint conditions and cannot be used in the denominator.
Direct differentiation gives $j_E'=0$,
$\rho_E'=\eta_E^\dagger M'\varphi_E$, and
\begin{equation}
\eta_E^\dagger BG_z\varphi_E
=Ez\rho_E-\frac{i\hbar}{2}j_E.
\label{pair:iii:flux}
\end{equation}
The neutral endpoint conditions give $j_E\equiv0$. Integrating
the derivative of Eq.~\eqref{pair:iii:flux} yields
\begin{align}
D_{G_z}
&=\frac{[\eta_E^\dagger BG_z\varphi_E]_0^L}{N_E}
=\frac{EL\rho_E(L)}{N_E},\nonumber\\
\mathcal V_{M,E}
&=\frac{E\delta}{\ell N_E}\int_0^L
z\,\operatorname{sech}^2\frac{z-a}{\ell}
\eta_E^\dagger\sigma_x\varphi_E\,dz,\nonumber\\
E&=D_{G_z}+\mathcal V_{M,E}.
\label{pair:iii:balance}
\end{align}
The boundary-domain viewpoint of
Refs.~\cite{EsteveFalcetoGiri2012,Sokolik2020}
motivates retaining the endpoint term. 

The parameter derivatives can be obtained without inverting $M$.
At fixed $L$, integration by parts in the differentiated pencil gives
\[
\begin{aligned}
N_E\partial_aE
&=-E\int_0^L\eta_E^\dagger(\partial_aM)\varphi_E\,dz,\\
N_E\partial_\ell E
&=-E\int_0^L\eta_E^\dagger(\partial_\ell M)\varphi_E\,dz.
\end{aligned}
\]
For this profile,
$\partial_aM=-M'$ and
$\ell\partial_\ell M=-(z-a)M'$.
At the moving right endpoint, the fixed boundary line implies
$\eta_E^\dagger(L)B[\partial_L\varphi_E(L)+\varphi_E'(L)]=0$.
The same Green identity gives
$N_E\partial_LE=-E\rho_E(L)$.
Consequently, at fixed $v_F$, $\delta$, and endpoint lines,
\begin{align}
D_{G_z}
&=-L\left(\frac{\partial E}{\partial L}\right)_{a,\ell},
\nonumber\\
\mathcal V_{M,E}
&=-a\left(\frac{\partial E}{\partial a}\right)_{L,\ell}
-\ell\left(\frac{\partial E}{\partial\ell}\right)_{L,a}.
\label{pair:iii:responses}
\end{align}
The temporal-gradient term includes both interface-position and
interface-width responses; the same derivatives obey
$E=-(L\partial_L+a\partial_a+\ell\partial_\ell)E$.
With the same nonzero global $N_E$, a shrinking interval around
a fixed smooth crossing satisfies
\begin{equation}
\frac{[\eta_E^\dagger BG_z\varphi_E]_{a-\epsilon}^{a+\epsilon}}
{N_E}
=O(\epsilon)\longrightarrow0
\qquad(\ell>0\ \text{fixed}).
\label{pair:iii:local}
\end{equation}
This local bracket is not an additional term in
Eq.~\eqref{pair:iii:balance}. The complete boundary and
temporal-gradient contributions can remain nonzero.
For real eigenvalues both contributions are real. For nonreal
eigenvalues the conjugate-energy pairing gives the corresponding
complex responses. Total reflection at prescribed real energy
therefore does not establish reality of the finite-interval spectrum.
The virial result is the explicit separation of the finite-system
energy into size, interface-position, and interface-width responses;
the reflection calculation determines the branch and flux properties
for the separately specified scattering problem.

\subsection{Landau levels: bulk scaling and edge sum rule}
\label{sec:landau}

In this subsection we apply the virial identity to Landau levels of the tetrad model in a uniform magnetic field. We show that in the bulk it reduces to a scaling relation that checks the spectra of the four types, including the complex levels of type III, and that at a wall it becomes a sum rule in which the boundary term is the force on the wall. We then combine the wall criterion with the collapse condition for the levels to identify the admissible edge geometries.

The standard procedure
$\hat p_i\to\pi_i=\hat p_i-eA_i$ (minimal coupling) modifies only $Q$, by the Hermitian matrix term
$-e\,\Sigma^ae^i{}_aA_i$, and leaves $M$ unchanged. Since $A_i$ is a real multiplicative function, it enters the
right and left equations consistently, the bilinear current~\eqref{eq:LR-current} and its conservation are unaffected,
and the pairing~\eqref{eq:natural-pairing} keeps its form. 

We first consider an infinite system. Landau-level states are normalizable in the plane perpendicular to $\mathbf B$, so no real-space boundary term arises there. Let $G_\perp=\tfrac12(x\hat p_x+\hat p_xx+y\hat p_y+\hat p_yy)$. With
$[\hat p_i,G_\perp]=-\ii\hat p_i$ and $[A_i,G_\perp]=\ii A_i$ ($i=x,y$),
\begin{gather}
[Q,G_\perp]=-\ii\,\bigl(Q_\perp+2W\bigr),
\label{eq:LL-commutator}
\end{gather}
where $Q_\perp=\Sigma^ae^i{}_a\pi_i,~ W=e\,\Sigma^ae^i{}_aA_i$, while $[M,G_\perp]=0$ and $[Q_\parallel,G_\perp]=0$, where $Q_\parallel=\Sigma^ae^z{}_a p_z$. Landau-level states are normalizable in the
plane, so no real-space defect arises there, and Eq.~\eqref{eq44main} gives
$\langle\eta|Q_\perp|\phi\rangle_g=-2\langle\eta|W|\phi\rangle_g$. The Hellmann--Feynman relations for
the pencil, $N_M\,\partial_BE=-\langle\eta|W|\phi\rangle_g/B$ and
$N_M\,\partial_{k_z}E=\langle\eta|\Sigma^ae^z{}_a|\phi\rangle_g$, with
$N_M=\langle\eta|M|\phi\rangle_g$, then turn $E\,N_M=\langle\eta|Q|\phi\rangle_g$ into
\begin{equation}
E_n(B,k_z)=2B\,\frac{\partial E_n}{\partial B}+k_z\frac{\partial E_n}{\partial k_z},
\label{eq:LL-bulk}
\end{equation}
which is equivalents to 
\begin{equation}
E_n(\lambda^2B,\lambda k_z)=\lambda\,E_n(B,k_z).
\label{eq:LL-bulk1}
\end{equation}
with some $\lambda=\text{const}$. Equation~\eqref{eq:LL-bulk}
holds for any constant tetrad and, with the pairing~\eqref{eq:natural-pairing}, for complex $E_n$ away from
exceptional points ($N_M\neq0$). It is Euler's theorem for $E_n=\sqrt B\,f_n(k_z/\sqrt B)$:
it fixes the $\sqrt B$ scaling but not the $n$ dependence, so in the bulk it serves as a check of
spectra.

Diagonalizing the pencil in a truncated oscillator basis we find the following spectra, all of which satisfy
Eq.~\eqref{eq:LL-bulk}. Let $\beta_\parallel=\bft\!\cdot\!\hat{\mathbf B}/v_F$ and $\bfw=0$ for the first two items.

(i) For $\bft\parallel\mathbf B$,
\begin{gather}
E_{n\ge1}^{\pm}(k_z)=\frac{\beta_\parallel\hbar v_Fk_z\pm\hbar v_F
\sqrt{k_z^2+2n(1-\beta_\parallel^2)/\ell_B^2}}{1-\beta_\parallel^2}\nonumber\\
E_0(k_z)=\frac{s\,\hbar v_Fk_z}{1-s\beta_\parallel},
\label{eq:LL-theta-par}
\end{gather}
where $s=\pm1$ is the polarization of the $n=0$ spinor (the product of the chirality and the sign of $eB_\parallel$).
At $k_z=0$, $E_n=\pm\hbar v_F\sqrt{2n}/(\ell_B\sqrt{1-\beta_\parallel^2})$, which reproduces the
enhancement of Eq.~\eqref{eq:slab-spectrum-quasi}. In the type-I sector the $n=0$ velocity $v_F/(1-s\beta_\parallel)$ is
renormalized by the temporal block.

(ii) For $\beta_\parallel^2>1$ (type III) the radicand in Eq.~\eqref{eq:LL-theta-par} is negative for
$|k_\parallel|<k_c(n)=\sqrt{2n(\beta_\parallel^2-1)}/\ell_B$: the levels $n\ge1$ form complex-conjugate pairs,
which merge at the exceptional points $k_z=\pm k_c(n)$ and are real outside. The $n=0$ level stays real, but for
$s\beta_\parallel>1$ its velocity changes sign, the analog of the chiral-mode reversal of type-II
nodes~\cite{UdagawaBergholtz2016,TchoumakovCivelliGoerbig2016,YuYaoYang2016}.

(iii) For $\bft\perp\mathbf B$ and $\bfw=0$, the bulk Landau levels do not depend on $\bft$: in
$(Q-EM)\phi=0$ the momentum enters through $v_F\pi_\perp+E\bft_\perp/v_F$, a constant,
energy-dependent shift of the guiding center. For $\bfw$ and $\bft$ both perpendicular to $\mathbf B$,
$|\bfw|<v_F$ and $k_z=0$,
\begin{equation}
E_n=\pm\frac{\hbar v_F}{\ell_B}\sqrt{2n}\;
\frac{\bigl(1-\omega^2/v_F^2\bigr)^{3/4}}{1+\bfw\!\cdot\!\bft/v_F^2}.
\label{eq:LL-omega-theta}
\end{equation}
For $\bft=0$ this is the known
tilted-cone result with collapse of the levels at $|\bfw_\perp|=v_F$.

The collapse criterion $|\bfw\times\hat{\mathbf B}|<v_F$ does not involve $\bft$. In the frame of the
tetrad the static magnetic field acquires an electric component of magnitude
$v_F|\bfw\times\mathbf B|$ and a magnetic one $v_F^2B$, and Landau levels exist only if the invariant
$B'^2-E'^2\propto v_F^2-|\bfw_\perp|^2$ is positive.

Let the sample be a strip with walls at $x=x_1<x_2$ (normal $\hat x\perp\bm{\mathcal B}$), Landau gauge
$A_y=\mathcal Bx$, $\pi_y=\hbar k_y-e\mathcal Bx$, and flux-free lines $u^\dagger B^xu=0$ of the
$\bft$-independent matrix $B^x=\Sigma^ae^x{}_a=v_F\sigma_x+\omega_x\Ione$, which do not depend on
$\mathcal B$, $k_y$, $k_z$ or $x_w$ (Sec.~\ref{sec:slab}); for complex $E$, $\eta$ is the solution at the
conjugate energy. With $G_x=-\ii\hbar(x\partial_x+\tfrac12)$ one has $[p_x,G_x]=-\ii\hbar p_x$ and
$[f(x),G_x]=\ii\hbar xf'$, so $[Q,G_x]=-\ii\hbar\,(B^xp_x+W_y)$ with $W_y=e\mathcal Bx\,B^y$. Integrating by parts
with the left equation, the commutator reduces to the boundary term,
$\langle\eta|[Q,G_x]|\phi\rangle_g=-\ii\hbar\bigl[\sqrt{-g}\,\eta^\dagger B^xG_x\phi\bigr]_{x_1}^{x_2}$.
Combined with the Hellmann--Feynman relations $N_M\partial_{\mathcal B}E=-\langle W_y\rangle/\mathcal B$,
$N_M\partial_{k_{y,z}}E=\hbar\langle B^{y,z}\rangle$ this gives
\begin{gather}
E=2\mathcal B\frac{\partial E}{\partial\mathcal B}+k_y\frac{\partial E}{\partial k_y}+k_z\frac{\partial E}{\partial k_z}+S_x\label{eq:LL-edge1},\\
S_x=\frac{\bigl[\sqrt{-g}\,\eta^\dagger B^xG_x\phi\bigr]_{x_1}^{x_2}}{N_M}.\nonumber
\label{eq:LL-edge}
\end{gather}
The Hellmann--Feynman relation for the wall positions, $N_M\partial_{x_2}E=\ii\hbar\sqrt{-g}\,\eta^\dagger
B^x\partial_x\phi|_{x_2}$ and $N_M\partial_{x_1}E=-\ii\hbar\sqrt{-g}\,\eta^\dagger B^x\partial_x\phi|_{x_1}$, together with
$\eta^\dagger B^x\phi=0$ at the walls, then gives $S_x=-\sum_{w}x_w\,\partial E/\partial x_w$, and substitution into
Eq.~\eqref{eq:LL-edge1} is Euler's theorem for $E(\mathcal B,k_y,k_z,x_1,x_2)$. The content of
Eq.~\eqref{eq:LL-edge1} is therefore that the dilation response is the boundary flux of the wavefunction, i.e.\ the
force on the walls. $S_x$ vanishes exponentially when the guiding center is far from the walls, and, since
$\partial_{k_y}E\to0$, the bulk result~\eqref{eq:LL-bulk} is recovered. For a single wall $E$ depends on $x_w$ and
$k_y$ only through $x_w-\hbar k_y/(e\mathcal B)$, whence $\partial_{x_w}E=-(e\mathcal B/\hbar)\,\partial_{k_y}E$ and
\begin{equation}
v_y=\frac1\hbar\frac{\partial E}{\partial k_y}=-\frac{1}{e\mathcal B}\frac{\partial E}{\partial x_w},
\label{eq:LL-drift}
\end{equation}
the $E\times\mathcal B$ drift in the force $\partial E/\partial x_w$ exerted by the wall. The relation is exact. The
edge identity~\eqref{eq:LL-edge1} also serves as a test of numerical edge dispersions: $S_x$ computed from the
wavefunctions at the walls must equal $-\sum_wx_w\partial_{x_w}E$.

For $\bfw=0$ the energy-dependent shift in item (iii) also determines the effect of $\bft$ on the edge. Its
components along the wall and along $\mathbf B$ shift the conserved momenta, $k_{y,z}\to k_{y,z}+E\vartheta_{y,z}/(\hbar v_F^2)$, while the
component along the normal gives a common phase of both spinor components, which leaves the flux-free lines unchanged. With
$\vartheta_z=0$ and $E^{(0)}(k_y)$ the dispersion at $\bft=0$ with the same boundary conditions,
\begin{equation}
E(k_y)=E^{(0)}\!\Bigl(k_y+\frac{E\vartheta_y}{\hbar v_F^2}\Bigr)
\ \Longrightarrow\
v_{\rm edge}=\frac{v^{(0)}}{1-\vartheta_yv^{(0)}/v_F^2},
\label{eq:LL-edge-theta}
\end{equation}
which reduces to $v_F/(1-s\beta_\parallel)$ of Eq.~\eqref{eq:LL-theta-par} for the chiral level.
% TODO before submission: verify Eq. (LL-edge-theta) numerically on a strip; derived analytically only.

Landau levels with a reflecting edge require both $|\bfw\times\hat{\mathbf B}|<v_F$ (levels do not collapse)
and $|\bfw\cdot\hat{\mathbf n}|<v_F$ (the wall criterion~\eqref{eq:slab-wall-criterion}), and neither involves $\bft$.
For a wall with $\hat{\mathbf n}\parallel\mathbf B$ and $\bfw_\perp=\bft_\perp=0$ the $n=0$ spinor is polarized and the wall form
restricted to it is the number $\omega_\parallel+sv_F$, which does not vanish for $|\omega_\parallel|\neq v_F$; no
flux-free condition exists within the $n=0$ sector, and a wall must mix Landau levels. In
the sectors with indefinite $M$ (types III and IV) the averages entering $S_x$ and $W$ are those of the pairing
$N_M=\int\sqrt{-g}\,\eta^\dagger M\phi$, with $\eta$ the left solution at the conjugate energy; near an exceptional point
$N_M\to0$ and the normalized defect $S_x=(\text{flux})/N_M$ diverges even though the flux
stays finite, which is the reason to keep the unnormalized form of Eq.~\eqref{eq:pencil-virial} as the primary one.

Summing the scaling relation~\eqref{eq:LL-bulk} over occupied states shows that the Fermi-surface part of the
grand potential is homogeneous of degree four, $\Omega(\lambda^2B,\lambda\mu,\lambda T)=\lambda^4\Omega$, for any tilt and
temporal-block parameters, which enter only through dimensionless ratios. Hence
\begin{equation}
4P=2BM+\mu n+Ts,
\label{eq:LL-thermo}
\end{equation}
with $P=-\Omega/V$, $M=-\partial_B\Omega/V$, $n=-\partial_\mu\Omega/V$, $s=-\partial_T\Omega/V$, $-2BM$ is the virial of the Lorentz force. The oscillatory part of $\Omega$ obeys the same relation separately,
\begin{equation}
2B\partial_B\Omega_{\rm osc}+\mu\,\partial_\mu\Omega_{\rm osc}+T\partial_T\Omega_{\rm osc}=4\,\Omega_{\rm osc},
\end{equation}
which constrains the oscillation phase. We write $\Omega_{\rm osc}=A(B,\mu,T)\cos(\phi+\phi_0)$, where the
amplitude $A$ varies slowly with $B,\mu$, and the phase $\phi(B,\mu)\gg1$ does not depend on $T$ (temperature enters
only through $A$). The derivatives of the cosine produce a term of order $A\phi$,
$-A\,(2B\partial_B\phi+\mu\,\partial_\mu\phi)\sin(\phi+\phi_0)$, whereas all other terms of the relation, including
$T\partial_T\Omega_{\rm osc}$ for $T\ll\mu$, are of order $A\ll A\phi$. Hence
$2B\partial_B\phi+\mu\,\partial_\mu\phi=0$, whose general solution is $\phi=\Phi(\mu^2/B)$. Since Onsager quantization
gives $\phi\propto1/B$, we obtain $\phi=2\pi F(\mu)/B$ with $F\propto\mu^2$, in agreement with the fact that the
oscillation frequency is proportional to the area of the Fermi-surface cross section, which scales as $\mu^2$ for
a linear dispersion. For a parabolic band the corresponding Euler relation gives $\phi=\Phi(\mu/B)$, i.e.\ $F\propto\mu$.
For the slow oscillations that arise in layered materials from the corrugation of the Fermi surface (see, e.g.,
Ref.~\cite{alisultanov2023quantum}), the interlayer hopping and the layer period are additional dimensional
parameters that break the homogeneity, and the relation no longer fixes the dependence of the phase on $\mu$.

Equivalently, the frequency scales exactly as
$F\propto\mu^2$ in all sectors with Landau levels, and the oscillations exist only for field directions with
$|\bfw\times\hat{\mathbf B}|<v_F$. These relations fix the scaling but not the amplitude, line shape or phase, and we do not extend them to the complex levels of type III, where a statistical interpretation of the non-Hermitian sector is required.

\section{Conclusion}
\label{conclusion}
We have derived stationary dilation identities for Weyl fermions of types I--IV directly from the first-order effective tetrad action, which fixes the right and left field equations, a conserved bilinear current, and the biorthogonal pairing inherited from it. The identity is formulated for the generalized eigenvalue pencil and separates an explicit tetrad-gradient response from a defect of the operator domain under dilation. This defect is a real-space boundary term in a finite sample and a regulator-edge term for a momentum cutoff; the response to scale-dependent effective parameters is a distinct contribution that is not part of the domain defect.

For a constant real tetrad the Hamiltonian is pseudo-Hermitian with respect to the temporal-block metric: types I and II are quasi-Hermitian, while types III and IV require a cross-branch biorthogonal pairing in the complex spectral region. In the exactly solvable slab with chiral-bag walls the boundary term equals the eigenvalue, the current-derived pairing is indispensable in the quasi-Hermitian sector, and the level spacing is enhanced by the temporal tetrad component, which makes it a direct measure of that component. A reflecting wall exists only if the normal component of the tilt velocity is smaller than the Fermi velocity; along the tilt axis of a type-II node only current-transmitting identifications remain, the finite-geometry counterpart of the one-way character of an analog horizon. At smooth type-I--type-II and type-I--type-III interfaces the identity gives an explicit boundary accounting, with no universal link between the boundary term and the analog Hawking temperature. In a magnetic field it yields an exact scaling relation for Landau levels of all four types, an edge sum rule in which the boundary term is the force on the wall, and a quadratic dependence of the oscillation frequency on the chemical potential.

\section{Acknowledgments}
The study is supported by the Ministry of Science and Higher Education of the Russian Federation (Goszadaniye) (No. FSMG-2026-0012). The virial analysis of Landau levels and quantum oscillations (Sec. IV.E) has been supported by the Russian Science Foundation (Project No. 26-12-00345). The work of H. Fan (Appendixes A-D) was supported by NSFC 12690010, 12690013 and NSF of Hubei Province 2026AFA008.

\appendix

\section{Tetrad conventions, chirality, and the current-derived pairing}
\label{app:conventions-chirality}

\subsection{Independent variations and the bilinear current}

Varying the independent right field gives
\begin{align}
\delta_{\bar\psi}S
&=\int d^4x\,\sqrt{-g}\,
 i\,\delta\bar\psi\gamma^a e^\mu{}_{a}\partial_\mu\psi,
\end{align}
Here $\delta\bar\psi$ is an arbitrary variation of the independent dual field. No derivative acts on $\delta\bar\psi$ because the original action is first order and one-sided and hence
\begin{equation}
\gamma^a e^\mu{}_{a}\partial_\mu\psi_R=0.
\label{eq:right-appA}
\end{equation}
Here $\psi_R$ is the right field selected by variation with respect to $\bar\psi$. The subscript $R$ denotes the biorthogonal right solution, not right-handed chirality.

Varying the field on which the derivative acts gives
\begin{align}
\delta_\psi S
={}&i\oint_{\partial\mathcal M}d\Sigma_\mu\,
\sqrt{-g}\,\bar\psi\gamma^a e^\mu{}_{a}\delta\psi
\nonumber\\
&-i\int d^4x\,
\partial_\mu\!\left(\sqrt{-g}\,\bar\psi\gamma^a
 e^\mu{}_{a}\right)\delta\psi.
\label{eq:left-variation-appA}
\end{align}
$\partial\mathcal M$ is the spacetime boundary, $\dd\Sigma_\mu$ is its directed hypersurface element, and $\delta\psi$ is the variation of the right field. The first term is the variational boundary flux.
For variations vanishing on the variational boundary,
\begin{equation}
\partial_\mu\!\left(\sqrt{-g}\,\bar\psi_L
\gamma^a e^\mu{}_{a}\right)=0.
\label{eq:left-appA}
\end{equation}
$\bar\psi_L$ is the independent left row solution that remains after the boundary variation is set to zero.

Equations~\eqref{eq:right-appA} and~\eqref{eq:left-appA} imply
\begin{equation}
J^\mu_{LR}=\sqrt{-g}\,\bar\psi_L\gamma^a
 e^\mu{}_{a}\psi_R,
\qquad
\partial_\mu J^\mu_{LR}=0.
\label{eq:current-appA}
\end{equation}
Here $J^\mu_{LR}$ is the conserved bilinear current constructed from the left and right solutions. The continuity equation follows by combining the two Euler-Lagrange equations.
In a genuinely non-Hermitian sector, $\bar\psi_L$ is an independent
dual solution; it is not identified with the Dirac adjoint of
$\psi_R$.

\subsection{Chiral decomposition}

We use
\begin{equation}
\gamma^a=
\begin{pmatrix}
0&\sigma^a\\
\bar\sigma^a&0
\end{pmatrix},~
\sigma^a=(1_2,\boldsymbol\sigma),~
\bar\sigma^a=(1_2,-\boldsymbol\sigma),
\label{eq:gamma-chiral-appA}
\end{equation}
$\sigma^a=(1_2,\boldsymbol\sigma)$ and $\bar\sigma^a=(1_2,-\boldsymbol\sigma)$ are the two chiral Pauli four-vectors and $1_2$ is the 2*2 unit matrix. Next we have
\begin{equation}
\psi=\begin{pmatrix}\psi_+\\ \psi_-\end{pmatrix}.
\end{equation}
$\psi_+$ and $\psi_-$ are right- and left-handed two-component chiral fields. Then the right field equation becomes
\begin{equation}
\sigma^a e^\mu{}_{a}\partial_\mu\psi_-=0,
\qquad
\bar\sigma^a e^\mu{}_{a}\partial_\mu\psi_+=0.
\label{eq:two-chiral-appA}
\end{equation}
The first equation acts on the left-handed chiral block and the second on the right-handed block. These chirality labels are distinct from the biorthogonal left/right labels used for $\psi_R$ and $\bar\psi_L$.
Introducing a chirality label $\chi=\pm1$,
\begin{equation}
\Sigma_\chi^a=(1_2,\chi\boldsymbol\sigma),
\end{equation}
Here $\chi=+1$ selects $\sigma^a$ and $\chi=-1$ selects $\bar\sigma^a$ in one compact notation. Both equations may be written as
\begin{equation}
\Sigma_\chi^a e^\mu{}_{a}\partial_\mu\chi_\chi=0.
\label{eq:one-chiral-appA}
\end{equation}
Here $\chi_\chi$ denotes the two-component field in the chirality sector $\chi$. The repeated $a$ is summed over local-frame components.

\subsection{Stationary reduction and conserved pairing}

Let
\begin{equation}
x^0=v_*t,
\qquad
\partial_0=v_*^{-1}\partial_t,
\qquad
\partial_0 e^\mu{}_{a}=0,
\end{equation}
Here $v_*$ converts time to length units, $\partial_0=v_*^{-1}\partial_t$, and $\partial_0e^\mu{}_{a}=0$ states that the tetrad is stationary.

Let 
\begin{equation}
\chi_\chi(t,\mathbf r)=e^{-iEt}\phi_\chi(\mathbf r),
\qquad p_i=-i\partial_i.
\end{equation}
Here $\phi_\chi$ is the stationary right spinor and $p_i=-\ii\partial_i$. Natural units $\hbar=1$ are used in this field-theory part unless $\hbar$ is restored explicitly.
Then
\begin{equation}
Q_\chi\phi_\chi=E M_\chi\phi_\chi,
\end{equation}
equation is the same pencil problem as Eq.~\eqref{eq15}. $Q_\chi$ and $M_\chi$ are defined as follow:
\begin{equation}
M_\chi=\frac1{v_*}\Sigma_\chi^a e^0{}_{a},
\qquad
Q_\chi=\Sigma_\chi^a e^i{}_{a}p_i.
\label{eq:MQ-appA}
\end{equation}
$M_\chi$ is the coefficient of the energy and $Q_\chi$ is the spatial first-order operator. The fixed chirality matrix $\Sigma_\chi^a$ appears in both blocks.
For the left row solution we write
$\zeta_\chi^\dagger(t,\mathbf r)=e^{+iEt}
\eta_\chi^\dagger(\mathbf r)$.  Its stationary equation is
\begin{equation}
i\partial_i\!\left[\sqrt{-g}\,\eta_\chi^\dagger
 B_\chi^i\right]
=E\sqrt{-g}\,\eta_\chi^\dagger M_\chi,
\qquad
B_\chi^i=\Sigma_\chi^a e^i{}_{a}.
\label{eq:left-stationary-appA}
\end{equation}
$\zeta_\chi^\dagger=e^{+\ii Et}\eta_\chi^\dagger$ is the left row solution, and $B_\chi^i$ is the spatial tetrad block before multiplication by $M_\chi^{-1}$. The derivative acts on the entire bracket.
The conserved charge is proportional to
\begin{equation}
N_{LR}=\int_\Sigma d^3x\,\sqrt{-g}\,
\eta_\chi^\dagger M_\chi\phi_\chi.
\label{eq:norm-appA}
\end{equation}
$N_{LR}$ is the conserved charge divided by the constant reference velocity. This value may be indefinite or complex in non-Hermitian sectors.
For complex $E$, the separated right mode grows or decays in time and
is not norm-stationary by itself.  The bilinear pairing remains time
independent because the dual row carries the matching factor
$e^{+iEt}$.

\section{Dilation algebra}
\label{app:commutators}

For
\begin{equation}
G=\frac12(x^ip_i+p_ix^i),
\qquad
[x^i,p_j]=\ii\delta^i{}_j,
\end{equation}
Here $\delta^i{}_j$ is the Kronecker delta and the canonical commutator fixes the normalization of $G$. Natural units $\hbar=1$ are used in this appendix.
\begin{equation}
G=-\ii\left(x^i\partial_i+\frac32\right),
\qquad
[p_i,G]=-\ii p_i.
\label{eq:dilation-basic-app-compact}
\end{equation}
The first relation is the coordinate form of the three-dimensional generator and the second states that momentum has dilation weight $-1$.
For any matrix-valued multiplication operator $F(\bfr)$,
\begin{equation}
[F,G]=\ii x^k\partial_kF.
\label{eq:dilation-multiplication-app-compact}
\end{equation}
$F(\bfr)$ is any matrix-valued multiplication operator. The commutator differentiates only its explicit position dependence.

Consequently,
\begin{align}
[H_W,G]
&=
[A^ip_i,G]
\nonumber\\
&=
-\ii A^ip_i
+
\ii x^k(\partial_kA^i)p_i
\nonumber\\
&=
-\ii\left(
H_W-x^k\partial_kH_W
\right),
\label{eq:app-kinetic-commutator-compact}
\end{align}
Here the middle line separates the canonical momentum scaling from the explicit scaling of $A^i$. The definition $x^k\partial_kH_W=x^k(\partial_kA^i)p_i$ is used in the final line. 

Similarly,
\begin{equation}
[U,G]=\ii x^k\partial_kU.
\label{eq40}
\end{equation}
Here $U(\bfr)$ is a scalar multiplication operator. Its commutator with $G$ is the ordinary Euler derivative of the potential.

\section{Operator domains and the real-space boundary contribution}
\label{app:boundary}

This appendix derives the real-space contribution
$\mathcal S_{\partial\Sigma}$ used in the stationary virial identity.  We
first determine the boundary form of the dilation generator, then derive
the Green identity of the left-ordered Weyl operator, and finally apply
it to the stationary left--right pair.  The derivation is valid for a
spatially varying matrix coefficient $A^i(\bfr)$; the constant-tetrad
formulas follow as a special case.

\subsection{Formal adjoint and Green identity of the Weyl operator}
\label{app:boundary-green}

Consider the left-ordered differential expression
\begin{equation}
H_W=A^i(\bfr)p_i
=-\ii A^i(\bfr)\partial_i.
\label{eq:HW-left-ordered-app}
\end{equation}
Here $H_W$ is the left-ordered differential expression, $A^i(\bfr)$ is a matrix coefficient, and $p_i=-\ii\partial_i$ acts on everything to its right.
For test spinors $\Phi$ and $\Psi$,
\begin{align}
\langle\Phi|H_W|\Psi\rangle_{\Sigma}
={}&
-\ii\int_{\Sigma}\dd^3x\,
\Phi^\dagger A^i\partial_i\Psi
\nonumber\\
={}&
-\ii\oint_{\partial\Sigma}\dd S_i\,
\Phi^\dagger A^i\Psi
+
\ii\int_{\Sigma}\dd^3x\,
\partial_i\!\left(\Phi^\dagger A^i\right)\Psi.
\label{eq:HW-parts-app}
\end{align}
Here $\langle\cdot|\cdot\rangle_\Sigma$ is the flat coordinate pairing over the region $\Sigma$. The first term on the second line is the boundary flux and the second is the bulk term after integration by parts.
The formal differential adjoint is consequently
\begin{equation}
H_W^{\mathrm{f}\dagger}\Phi
=-\ii\partial_i\!\left(A^{i\dagger}\Phi\right)
=p_iA^{i\dagger}\Phi
=\left(A^{i\dagger}p_i-\ii\partial_iA^{i\dagger}\right)\Phi .
\label{eq:formal-adjoint-app}
\end{equation}
Here $H_W^{{\rm f}\dagger}$ is the formal adjoint differential expression. The equality does not yet specify the operator domain of the actual adjoint.

Equations~\eqref{eq:HW-parts-app} and
\eqref{eq:formal-adjoint-app} give
\begin{equation}
\langle\Phi|H_W|\Psi\rangle_{\Sigma}
-
\langle H_W^{\mathrm{f}\dagger}\Phi|\Psi\rangle_{\Sigma}
=
-\ii\oint_{\partial\Sigma}\dd S_i\,
\Phi^\dagger A^i\Psi .
\label{eq:green-identity-app}
\end{equation}
$\dd S_i=n_i\dd S$ is the directed surface element. This Green identity is the first-order analogue of integration by parts.
It is useful to define the boundary form
\begin{equation}
\mathfrak b_{\partial\Sigma}[\Phi,\Psi]
=
-\ii\oint_{\partial\Sigma}\dd S_i\,
\Phi^\dagger A^i\Psi.
\label{eq:boundary-form-app}
\end{equation}
Here $\mathfrak b_{\partial\Sigma}[\Phi,\Psi]$ is the sesquilinear boundary form. The fraktur symbol is a functional of two test spinors.
The actual adjoint $H_W^\dagger$ is obtained from the formal expression
in Eq.~\eqref{eq:formal-adjoint-app} only after the domains are fixed.

The left and right domains must be chosen so that
\begin{equation}
\mathfrak b_{\partial\Sigma}[\Phi,\Psi]=0,
\qquad
\Phi\in D(H_W^\dagger),
\quad
\Psi\in D(H_W),
\label{eq:domain-condition-app}
\end{equation}
$D(H_W)$ and $D(H_W^\dagger)$ are the right and adjoint domains. Vanishing of the boundary form for all admissible pairs is the condition required for the adjoint relation.

The surface term is a node-resolved continuum identity.  A microscopic
crystal termination can mix distinct Weyl nodes, and the admissible boundary
conditions generally depend on the multicone or lattice completion.  The
continuum conditions should therefore be interpreted as self-adjoint
extensions of the low-energy operator rather than as universal surface
conditions of a Weyl crystal
\cite{SeradjehVennettilli2018,BurrelloEtAl2019}.

Even if Eq.~\eqref{eq:domain-condition-app} holds for $\Psi_R$, it need not
hold with $\Psi_R$ replaced by $G\Psi_R$.  This is the operator-domain origin
of the virial boundary contribution.

\subsection{Boundary contribution to the stationary commutator}
\label{app:boundary-commutator}

Let
\begin{equation}
H=H_W+U(\bfr),~
H|\Psi_R\rangle=E|\Psi_R\rangle,~
\langle\Psi_L|H=E\langle\Psi_L|,
\label{eq:LR-stationary-app}
\end{equation}
$H=H_W+U$ is the full stationary operator and $\Psi_R,\Psi_L$ are a right ket and left row with the same eigenvalue $E$. The scalar potential $U(\bfr)$ is assumed real and multiplicative. In
coordinate form, the left equation is
\begin{equation}
\ii\partial_i\!\left(\Psi_L^\dagger A^i\right)
+
\Psi_L^\dagger U
=
E\Psi_L^\dagger .
\label{eq:left-differential-app}
\end{equation}
The derivative acts on the complete flux row $\Psi_L^\dagger A^i$. This is the coordinate form of the left eigenvalue equation used in the weak integration-by-parts calculation.
Integration by parts yields
\begin{equation}
\begin{split}
\langle\Psi_L|HG|\Psi_R\rangle
&= -\ii\oint_{\partial\Sigma}\dd S_i\,
\Psi_L^\dagger A^iG\Psi_R \\
&\quad +\ii\int_{\Sigma}\dd^3x\,
\partial_i\!\left(\Psi_L^\dagger A^i\right)G\Psi_R \\
&\quad +\int_{\Sigma}\dd^3x\,
\Psi_L^\dagger U G\Psi_R.
\end{split}
\label{eq:HG-parts-app}
\end{equation}
The first term is the surface remainder from $H_WG$, while the two bulk terms contain the left differential equation and the scalar potential. The generator acts on $\Psi_R$ before integration.

Using Eq.~\eqref{eq:left-differential-app}, the two volume terms combine
to give
\begin{equation}
\langle\Psi_L|HG|\Psi_R\rangle
=
-\ii\oint_{\partial\Sigma}\dd S_i\,
\Psi_L^\dagger A^iG\Psi_R
+
E\langle\Psi_L|G|\Psi_R\rangle.
\label{eq:HG-final-app}
\end{equation}
The two volume integrals of Eq.~\eqref{eq:HG-parts-app} have been combined using the left stationary equation. The remaining bulk matrix element contains only the eigenvalue $E$.
On the other hand, the right stationary equation gives
\begin{equation}
\langle\Psi_L|GH|\Psi_R\rangle
=
E\langle\Psi_L|G|\Psi_R\rangle.
\label{eq:GH-final-app}
\end{equation}
The right eigenvalue equation is used before applying $G$, so no integration by parts is needed in this ordering. Subtracting Eq.~\eqref{eq:GH-final-app} from
Eq.~\eqref{eq:HG-final-app}, we obtain
\begin{equation}
\langle\Psi_L|[H,G]|\Psi_R\rangle_{\partial\Sigma}
=
-\ii\oint_{\partial\Sigma}\dd S_i\,
\Psi_L^\dagger A^iG\Psi_R .
\label{eq:comm-boundary-app}
\end{equation}
The bulk eigenvalue terms cancel between $HG$ and $GH$, leaving only the boundary contribution to the commutator.
With
\begin{equation}
N_{LR}=\langle\Psi_L|\Psi_R\rangle,
\qquad
\frac{1}{N_{LR}}
\langle\Psi_L|[H,G]|\Psi_R\rangle_{\partial\Sigma}
=-\ii\mathcal S_{\partial\Sigma},
\label{eq:S-convention-app}
\end{equation}
There the second relation defines the sign convention for $\mathcal S_{\partial\Sigma}$ used throughout the paper.
Eq.~\eqref{eq:comm-boundary-app} becomes
\begin{equation}
\mathcal S_{\partial\Sigma}
=
\frac{1}{N_{LR}}
\oint_{\partial\Sigma}\dd S_i\,
\Psi_L^\dagger A^iG\Psi_R .
\label{eq:S-boundary-app-G}
\end{equation}
The surface flux is normalized by the conserved overlap $N_{LR}$. 
Finally, using Eq.~\eqref{eq:G-coordinate},
\begin{equation}
\mathcal S_{\partial\Sigma}
=
-\frac{\ii}{N_{LR}}
\oint_{\partial\Sigma}\dd S_i\,
\Psi_L^\dagger A^i
\left(x^j\partial_j+\frac{3}{2}\right)\Psi_R .
\label{eq:S-boundary-app-explicit}
\end{equation}
This derivation also shows explicitly why a scalar multiplication
operator $U(\bfr)$ produces no independent real-space surface term.

For the stationary reduction of the effective tetrad action,
\begin{equation}
B^i=\Sigma^a e^i{}_{a},
\qquad
A^i=M^{-1}B^i,
\qquad
\Psi_L^\dagger=\sqrt{-g}\,\eta^\dagger M.
\label{eq:current-definitions-app}
\end{equation}
Here $B^i$ is the spatial pencil coefficient, $A^i=M^{-1}B^i$ is the Hamiltonian coefficient, and the densitized left row contains the current metric $M$.
Therefore
\begin{equation}
\Psi_L^\dagger A^i
=
\sqrt{-g}\,\eta^\dagger B^i .
\label{eq:current-flux-app}
\end{equation}
Multiplication by $M^{-1}$ cancels the $M$ contained in the densitized left state, leaving the spatial current flux factor.
For $\Psi_R=\phi$, the spatial bilinear current is
\begin{equation}
J^i_{LR}
=
\sqrt{-g}\,\eta^\dagger B^i\phi
=
\Psi_L^\dagger A^i\Psi_R.
\label{eq:spatial-current-app}
\end{equation}
Here $J^i_{LR}$ is the spatial component of the conserved bilinear current. The final equality expresses it in Hamiltonian variables.
Thus the flux matrix entering
Eq.~\eqref{eq:S-boundary-app-explicit} is fixed by the same action that
determines the stationary left--right pairing.

\subsection{Constant-tetrad specialization}
\label{app:boundary-constant}

For a constant tetrad on a finite spatial region, write
\begin{equation}
H_\tau=A_\tau^{\,i}p_i+U(\bfr),
\qquad
A_\tau^{\,i}=\text{constant},
\qquad
\tau=\mathrm{I},\mathrm{II},\mathrm{III},\mathrm{IV},
\label{eq:Htau-constant-app}
\end{equation}
$\tau$ labels the four constant-tetrad sectors and $\Delta$ is now a finite spatial region, not the spectral discriminant $\Delta(\bfp)$.
and define
\begin{equation}
N_\tau
=
\int_{\Delta}\dd^3x\,
\Psi_{L,\tau}^\dagger\Psi_{R,\tau}.
\label{eq:Ntau-app}
\end{equation}
Here $N_\tau$ is the left-right normalization restricted to the finite region $\Delta$ for type $\tau$.

Equation~\eqref{eq:S-boundary-app-explicit} then reduces to
\begin{equation}
\mathcal S_{\Delta}^{(\tau)}
=
-\frac{\ii}{N_\tau}
\oint_{\partial\Delta}\dd S_i\,
\Psi_{L,\tau}^\dagger A_\tau^{\,i}
\left(x^j\partial_j+\frac{3}{2}\right)
\Psi_{R,\tau}.
\label{eq:S-delta-general-app}
\end{equation}
Here $\partial\Delta$ is the boundary of the finite region and $A_\tau^{\,i}$ is constant. This single formula generates all type-specific surface expressions below.
For the representative constant tetrads used in the main text, the
coefficient matrices are
\begin{align}
A_{\mathrm I}^{\,i}
&=v_F\sigma_i,
\quad
(\boldsymbol\omega=\boldsymbol\vartheta=0),
\label{eq:A-I-app}
\\
A_{\mathrm {II}}^{\,i}
&=v_F\sigma_i+\omega_i\Ione,
\quad
(\boldsymbol\vartheta=0),
\label{eq:A-II-app}
\\
\begin{split}
A_{\mathrm {III/IV}}^{\,i}
&=
\frac{1}{1-\beta^2}
\Bigl[
 v_F\sigma_i
 +(\omega_i+\vartheta_i)\Ione
 +\frac{\omega_i}{v_F}
  (\bfsigma\!\cdot\!\boldsymbol\vartheta)
\\
&\qquad
 -\ii\varepsilon_{aij}\sigma_a\vartheta_j
\Bigr],
\qquad
\beta=\frac{|\boldsymbol\vartheta|}{v_F}.
\end{split}
\label{eq:A-III-IV-app}
\end{align}
Here the three displayed coefficient matrices correspond to the representative type-I, type-II, and common type-III/IV Hamiltonians. The Levi-Civita term is responsible for the anti-Hermitian part in the overtemporal sectors.
Accordingly, the type-I representative has
\begin{equation}
\mathcal S_{\Delta}^{(\mathrm I)}
=
-\frac{\ii v_F}{N_{\mathrm I}}
\oint_{\partial\Delta}\dd S_i\,
\Psi_{L,\mathrm I}^\dagger\sigma_i
\left(x^j\partial_j+\frac{3}{2}\right)
\Psi_{R,\mathrm I}.
\label{eq:S-type-I-app}
\end{equation}
Here the left and right type-I states may be chosen equal for the untilted Hermitian representative, and $N_{\rm I}$ is their finite-region normalization.
For the type-II representative,
\begin{equation}
\mathcal S_{\Delta}^{(\mathrm {II})}
=
-\frac{\ii}{N_{\mathrm {II}}}
\oint_{\partial\Delta}\dd S_i\,
\Psi_{L,\mathrm {II}}^\dagger
\left(v_F\sigma_i+\omega_i\Ione\right)
\left(x^j\partial_j+\frac{3}{2}\right)
\Psi_{R,\mathrm {II}}.
\label{eq:S-type-II-app}
\end{equation}
Here the matrix in parentheses is the type-II normal velocity coefficient. The formula retains distinct left and right states so that it also applies to generalized biorthogonal realizations.
The formal expression \eqref{eq:S-type-II-app} presupposes a domain on
which the wall form can be annihilated; by
Eq.~\eqref{eq:slab-wall-criterion} this requires
$|\bfw\cdot\hat{\mathbf n}|<v_F$, i.e., walls sufficiently transverse
to the tilt.
For $\tau=\mathrm{III},\mathrm{IV}$, one common expression is sufficient:
\begin{equation}
\begin{split}
\mathcal S_{\Delta}^{(\tau)}
&=
-\frac{\ii}{N_\tau(1-\beta^2)}\oint_{\partial\Delta}\dd S_i\,
\Psi_{L,\tau}^\dagger
\\
&\quad
\Bigl[
 v_F\sigma_i
 +(\omega_i+\vartheta_i)\Ione+\frac{\omega_i}{v_F}
  (\bfsigma\!\cdot\!\boldsymbol\vartheta)
 -\ii\varepsilon_{aij}\sigma_a\vartheta_j
\Bigr]
\\
&\quad
\times
\left(x^k\partial_k+\frac{3}{2}\right)
\Psi_{R,\tau},
\qquad
\tau=\mathrm{III},\mathrm{IV}.
\end{split}
\label{eq:S-type-III-IV-app}
\end{equation}
Here $\tau={\rm III,IV}$ and the same surface operator applies in both sectors. The distinction between types III and IV lies in the parameter domain,
not in the algebraic form of the surface integral.  In the
non-Hermitian sectors the left and right states in these expressions
must be kept distinct.

\subsection{Finite-size scaling}
\label{app:boundary-finite-size}

Assume now that $U=0$, the matrices $A_\tau^{\,i}$ are constant, no
ultraviolet regulator introduces an additional length, the boundary
conditions are scale covariant, and the sample size $R$ is the only
real-space length scale.  For an isolated differentiable eigenvalue,
dimensional scaling gives
\begin{equation}
E_n^{(\tau)}(R)=\frac{\varepsilon_n^{(\tau)}}{R}.
\label{eq:E-R-scale-app}
\end{equation}
Here $R$ is the sole physical size of the sample and $\varepsilon_n^{(\tau)}$ is an $R$-independent spectral constant with dimensions of energy times length.
The domain version of the Hellmann--Feynman relation then identifies
\begin{equation}
\mathcal S_{\Delta,n}^{(\tau)}
=-R\frac{\partial E_n^{(\tau)}}{\partial R}.
\label{eq:S-R-derivative-app}
\end{equation}
The derivative is taken at fixed dimensionless boundary parameters and fixed Hamiltonian coefficients. It measures the response of the level to dilation of the sample.
Under the assumptions stated above,
\begin{equation}
\mathcal S_{\Delta,n}^{(\tau)}
=-R\frac{\partial E_n^{(\tau)}}{\partial R}
=E_n^{(\tau)}.
\label{eq:S-equals-E-app}
\end{equation}
Here the last equality follows specifically from the $R^{-1}$ spectrum.  If $E_n^{(\tau)}$ is complex, Eq.~\eqref{eq:S-R-derivative-app} is a complex spectral sensitivity.

\section{Regulator-edge contribution and scale dependence of effective parameters}
\label{app:cutoff}

This appendix separates two effects that must not be identified.  The first is
the change of the regulated operator domain under a spatial dilation.  The
second is an explicit cutoff dependence of the parameters entering the
effective Hamiltonian.  Only the first effect is generated by the ordinary
commutator with the dilation generator.

\subsection{Transformation of the regulator}

Let
\begin{equation}
D_\lambda=\exp[-\ii(\ln\lambda)G]
\end{equation}
Here $D_\lambda$ is the finite dilation operator and $\lambda>0$ is the scale factor. This $D_\lambda$ is unrelated to the scalar $D=1-\beta^2$ used in the spectrum.
And let $P_\Lambda$ denote a sharp momentum projector.  
\begin{equation}
D_\lambda^{-1}P_\Lambda D_\lambda=P_{\lambda\Lambda},
\end{equation}
$P_\Lambda$ projects onto the momentum domain below cutoff $\Lambda$. The equation states that dilation maps that domain to one with cutoff $\lambda\Lambda$.
Differentiation at $\lambda=1$ gives
\begin{equation}
[P_\Lambda,G]
=\ii\Lambda\partial_\Lambda P_\Lambda.
\label{eq:projector-commutator-app}
\end{equation}
$\partial_\Lambda P_\Lambda$ is the motion of the cutoff projector with its scale. 
For a smooth regulator $R_\Lambda=f(|\bfp|/\Lambda)$ the same relation holds,
\begin{equation}
[R_\Lambda,G]
=\ii\Lambda\partial_\Lambda R_\Lambda.
\end{equation}
Here $R_\Lambda=f(|\bfp|/\Lambda)$ is a smooth regulator function. The symbol $R_\Lambda$ is not a right eigenvector; it is an operator-valued multiplication function in momentum space.
The smooth form is preferable whenever products of a step function and a delta
distribution would otherwise be ambiguous.

\subsection{Cutoff-domain term in the virial commutator}

Consider first
\begin{equation}
H_\Lambda=P_\Lambda h(\Lambda)P_\Lambda.
\label{eq:H-reg-app}
\end{equation}
$h(\Lambda)$ is the unprojected effective Hamiltonian and $H_\Lambda$ is the regulated operator acting in the projected domain.
The ordinary commutator is
\begin{align}
[H_\Lambda,G]
={}&P_\Lambda[h,G]P_\Lambda
+[P_\Lambda,G]hP_\Lambda
+P_\Lambda h[P_\Lambda,G]
\nonumber\\
={}&P_\Lambda[h,G]P_\Lambda
+\ii\Lambda\Big[
(\partial_\Lambda P_\Lambda)hP_\Lambda
+P_\Lambda h(\partial_\Lambda P_\Lambda)
\Big].
\label{eq:H-reg-commutator-app}
\end{align}
Here the first term is the projected bulk commutator and the last two terms are generated by motion of the cutoff boundary. No derivative of the scale-dependent effective parameters appears in this canonical commutator.
Thus the regulator-induced domain contribution is
\begin{equation}
\mathcal C_\Lambda
=
\frac{\Lambda}{N_{LR}}
\left\langle\Psi_L\left|
(\partial_\Lambda P_\Lambda)hP_\Lambda
+P_\Lambda h(\partial_\Lambda P_\Lambda)
\right|\Psi_R\right\rangle.
\label{eq:C-Lambda-app}
\end{equation}
Here $\mathcal C_\Lambda$ is the normalized sum of the two projector-edge terms. It is the momentum-space analogue of a boundary defect.
No term proportional to $\partial_\Lambda h$ occurs in
Eq.~\eqref{eq:H-reg-commutator-app}, the canonical commutator acts
on the dynamical operators while holding the numerical effective
parameters fixed. Their prescribed dependence on $\Lambda$ is included
only when a derivative with respect to $\Lambda$ is taken.

If $h(\bfp)$ commutes with a spherical sharp projector, differentiation of
$P_\Lambda^2=P_\Lambda$ gives
\begin{equation}
(\partial_\Lambda P_\Lambda)P_\Lambda
+P_\Lambda(\partial_\Lambda P_\Lambda)
=\partial_\Lambda P_\Lambda,
\end{equation}
The identity is the derivative of the projector equation $P_\Lambda^2=P_\Lambda$. It is used only when $h(\bfp)$ commutes with the spherical projector.
The Eq.~\eqref{eq:C-Lambda-app} becomes
\begin{equation}
\mathcal C_\Lambda
=
\frac{\Lambda}{N_{LR}}
\left\langle\Psi_L\left|
h(\bfp)\partial_\Lambda P_\Lambda
\right|\Psi_R\right\rangle.
\end{equation}
The edge contribution simplifies to a single insertion of $\partial_\Lambda P_\Lambda$ because of the projector identity and commutativity assumptions.

For
\begin{equation}
P_\Lambda=\Theta(\Lambda-|\bfp|),
\qquad
\partial_\Lambda P_\Lambda=\delta(\Lambda-|\bfp|),
\end{equation}
Here $\Theta$ is the Heaviside step function and $\delta$ is the Dirac delta distribution. The argument $|\bfp|$ is the radial momentum magnitude.
This yields the formal shell expression
\begin{equation}
\mathcal C_\Lambda
=
\frac{\Lambda}{N_{LR}}
\oint_{|\bfp|=\Lambda}\frac{\dd S_{\bfp}}{(2\pi)^3}
\widetilde\Psi_L^\dagger(\bfp)
 h(\bfp)
\widetilde\Psi_R(\bfp).
\label{eq:C-shell-app}
\end{equation}
Here $\dd S_{\bfp}$ is the area element on the momentum sphere $|\bfp|=\Lambda$, and tildes denote momentum-space spinors. The factor $(2\pi)^{-3}$ corresponds to the Fourier-transform convention used in the paper. Equation~\eqref{eq:C-shell-app} is understood as the
sharp-cutoff limit of a smooth regulator. Products of
$\Theta(\Lambda-|\bfp|)$ and
$\delta(\Lambda-|\bfp|)$ are otherwise distributionally
ambiguous at the cutoff surface.

\subsection{Scale dependence of effective parameters}

The full parameter derivative of Eq.~\eqref{eq:H-reg-app} is
\begin{align}
\partial_\Lambda H_\Lambda
={}&(\partial_\Lambda P_\Lambda)hP_\Lambda
+P_\Lambda h(\partial_\Lambda P_\Lambda)
\nonumber\\
&+P_\Lambda(\partial_\Lambda h)P_\Lambda.
\end{align}
Here the first two terms differentiate the regulator projectors and the third differentiates the Hamiltonian parameters at fixed projector. This is a parameter derivative, not a commutator identity.
We define the contribution from the scale dependence
of the effective parameters by
\begin{equation}
\mathcal R_\Lambda
=
\frac{\Lambda}{N_{LR}}
\left\langle\Psi_L\left|
P_\Lambda(\partial_\Lambda h)P_\Lambda
\right|\Psi_R\right\rangle.
\label{eq:R-Lambda-app}
\end{equation}
Here $\mathcal R_\Lambda$ is the normalized running-parameter contribution. If the effective Hamiltonian depends on $\Lambda$ only through
prescribed differentiable parameters,
$h=h(g_1(\Lambda),\ldots,g_N(\Lambda))$, the chain rule gives
\begin{equation}
\mathcal R_\Lambda
=
\frac{1}{N_{LR}}
\sum_a\left(\Lambda\frac{\dd g_a}{\dd\Lambda}\right)
\left\langle\Psi_L\left|
P_\Lambda\frac{\partial h}{\partial g_a}P_\Lambda
\right|\Psi_R\right\rangle.
\label{Parametercontrib}
\end{equation}
Here $\Lambda\,\dd g_a/\dd\Lambda$ is the derivative of $g_a$ with
respect to the logarithmic cutoff scale. The index $a$ labels the
effective parameters and is unrelated to the local-frame index.
Equation~\eqref{Parametercontrib} expresses a chain-rule response
to prescribed parameter dependence; the functions $g_a(\Lambda)$
are not derived from a microscopic calculation in this work.

For an isolated differentiable eigenvalue and a biorthogonal normalization
$N_{LR}=1$, the Hellmann--Feynman relation gives
\begin{equation}
\Lambda\frac{\dd E}{\dd\Lambda}
=\mathcal C_\Lambda+\mathcal R_\Lambda.
\label{eq:HF-total-app}
\end{equation}
Here $E(\Lambda)$ is an isolated differentiable eigenvalue. The equality is the biorthogonal Hellmann--Feynman response and includes both the variation of the regulator and the
scale dependence of the effective parameters.
The generalized VT for Dirac materials in
Ref.~\cite{Sokolik2016} contains a genuine band-cutoff contribution derived
from a microscopic tight-binding description.  Equation~\eqref{eq:C-shell-app}
should be described as its one-particle continuum analogue, not as a complete
many-body anomaly calculation.

\bibliographystyle{apsrev4-2}
\bibliography{references_PRE_clean}

\end{document}